\documentclass[aps,pra,twocolumn,superscriptaddress,nofootinbib,longbibliography]{revtex4-2}
\usepackage{amsmath,amssymb,amsthm}
\usepackage{mathtools}
\usepackage{booktabs}
\usepackage{graphicx}
\usepackage{thmtools}
\usepackage{thm-restate}
\usepackage[colorlinks=true,allcolors=blue]{hyperref}
\usepackage{orcidlink}

\makeatletter
\newcommand{\bib@saveddoi}{}
\def\bib@splitdoi#1https://doi.org/\bib@stop{\def\bib@saveddoi{#1}}
\def\bib@testdoi#1https://doi.org/#2\bib@stop{%
  \if\relax\detokenize{#2}\relax
    \def\bib@saveddoi{}%
  \else
    \bib@splitdoi#2\bib@stop
  \fi
}
\AtBeginEnvironment{thebibliography}{%
  \urlstyle{same}%
  \let\bib@orighref\href
  \let\bib@origBibitemShut\BibitemShut
  \renewcommand{\href}[2]{%
    \bib@testdoi#1https://doi.org/\bib@stop
    \ifx\bib@saveddoi\@empty
      \bib@orighref{#1}{#2}%
    \else
      #2%
    \fi
  }%
  \renewcommand{\BibitemShut}[1]{%
    \ifx\bib@saveddoi\@empty\else
      ,\ \bib@orighref{https://doi.org/\bib@saveddoi}{doi:\expandafter\nolinkurl\expandafter{\bib@saveddoi}}%
      \def\bib@saveddoi{}%
    \fi
    \bib@origBibitemShut{#1}%
  }%
}
\makeatother

\theoremstyle{definition}

\theoremstyle{remark}

\newcommand{\CC}{\mathbb{C}}
\newcommand{\NN}{\mathbb{N}}
\newcommand{\RR}{\mathbb{R}}
\newcommand{\ZZ}{\mathbb{Z}}

\DeclareMathOperator{\tr}{tr}
\DeclareMathOperator{\id}{id}
\DeclareMathOperator{\im}{im}
\DeclareMathOperator{\rank}{rank}
\DeclareMathOperator{\poly}{poly}
\DeclareMathOperator{\dom}{dom}

\DeclarePairedDelimiter{\norm}{\lVert}{\rVert}
\DeclarePairedDelimiter{\abs}{\lvert}{\rvert}
\DeclarePairedDelimiter{\floor}{\lfloor}{\rfloor}
\DeclarePairedDelimiter{\ceil}{\lceil}{\rceil}

\newcommand{\ket}[1]{\lvert #1\rangle}
\newcommand{\bra}[1]{\langle #1\rvert}
\DeclarePairedDelimiter{\expval}{\langle}{\rangle}

\newcommand{\dd}[1]{\,\mathrm{d}#1}
\newcommand{\dv}[2]{\frac{\mathrm{d}#1}{\mathrm{d}#2}}

\graphicspath{{./images/}}

\begin{document}

\title{The Resource Cost of Qubit-to-Oscillator State Transfer in Hybrid Quantum Processors}

\author{Jim Furches\,\orcidlink{0009-0008-2852-4208}}
\email{james.furches@pnnl.gov}
\affiliation{Physical Detection Systems and Deployment Division, Pacific Northwest National Laboratory, Richland, WA 99354, USA}

\author{Carlos Ortiz Marrero\,\orcidlink{0000-0001-8302-1322}}
\email{carlos.ortiz.marrero@colostate.edu}
\affiliation{Physical Detection Systems and Deployment Division, Pacific Northwest National Laboratory, Richland, WA 99354, USA}
\affiliation{Department of Computer Science, Colorado State University, Fort Collins, CO 80524, USA}

\begin{abstract}
Hybrid quantum processors pair discrete qubits with oscillator modes for protocols such as the bosonic quantum Fourier transform, bosonic error correction, and quantum transduction. Transfer-based implementations require encoding an unknown multi-qubit state into these modes. Combining quantum data compression with photon-number truncation, this work establishes a lower bound on the average photon number needed for approximate state transfer under any encoding or decoding protocol. For a maximally mixed input and fixed error, this minimum mean photon number grows exponentially with the number of qubits encoded per mode. For fixed qubits per mode, the bound is tight in the many-mode limit, matching the lowest-energy Fock-state encoding. This energy lower bound directly translates into circuit cost: without squeezing or high-energy initial states, standard unitary hybrid gate sets require exponentially large displacement amplitudes or sideband gate counts. An explicit circuit encoding qubits across both oscillator quadratures matches this displacement scaling, and numerical simulations of native hybrid circuits confirm these trade-offs. Active inline squeezing proportional to the qubits per mode reduces transfer time to polynomial scaling, yet cannot reduce the final mean photon number. Scalable transfer-based hybrid protocols must therefore scale the number of oscillator modes with the number of transferred qubits.
\end{abstract}

\maketitle

\section{Introduction}\label{sec:introduction}
Hybrid continuous-variable and discrete-variable (CV-DV) quantum processors
couple discrete qubits to bosonic oscillator modes so that each subsystem
executes operations native to its physical structure
\cite{liu2026hybrid,crane2026hybrid,kemper2025hybrid}. A flagship motivation for this
architecture is the quantum Fourier transform (QFT): whereas an $n$-qubit QFT
on discrete qubits requires $O(n^2)$ gates \cite{nielsen2010quantum} (or
$O(n \log n)$ gates for an approximate QFT
\cite{coppersmith2002approximate,barenco1996approximate}), a continuous
Fourier transform between the position and momentum quadratures of a bosonic
oscillator is a single passive $\pi/2$ phase-space rotation
\cite{weedbrook2012gaussian,liu2026hybrid}. Recent hybrid proposals seek to exploit this native
structure by transferring an $n$-qubit register into a single oscillator
\cite{liu2025toward} or $m$ oscillators \cite{bierman2026scalable}, building
on controlled-displacement mappings between qubits and bosonic modes
\cite{hastrup2022universal,bjerrum2025mapping}. This raises a central architectural question: even if the native bosonic
Fourier transform itself were free, does the physical cost of transferring
quantum states across the qubit-oscillator interface offset the apparent
computational advantage?

The same state-transfer interface governs a broader class of hybrid quantum
tasks beyond the QFT. Examples include encoding logical registers into bosonic
quantum error-correcting
codes~\cite{gottesman2001encoding,michael2016new,grimsmo2020quantum,royer2022encoding,putterman2025hardware,mehta2026entangling}
and multimode bosonic
memories~\cite{hann2019hardware,weiss2024quantum,huang2026fast}, constructing
oscillator qudits~\cite{liu2021constructing}, and transducing superconducting
registers into optical or acoustic modes for distributed quantum
networking~\cite{zhong2020proposal,krastanov2021optically,wu2021deterministic,zhong2022microwave,knorzer2026distributed}.
Across all of these settings, a central design parameter is the qubits-per-mode
packing density $\ell = n/m$, which controls how many logical qubits are
compressed into each oscillator.

Existing constructive transfer protocols incur a large resource overhead as
$\ell$ grows. For single-mode state transfer ($m = 1$), Liu et
al.~\cite{liu2025toward} design quantum-signal-processing (QSP) circuits that
use $O(\Delta 2^n)$ total displacement amplitude at quadrature grid spacing
$\Delta$, starting either from the vacuum/Gaussian states or from
offline-prepared position-space \texttt{sinc} (or squeezed-vacuum) resource
states. Extending this framework to parallel $n$-qubit-to-$m$-mode transfer,
Bierman et al.~\cite{bierman2026scalable} achieve per-mode displacement
$O(\Delta 2^{\ell})$ and total mean photon number $O(m 2^{2\ell}\Delta^2)$,
reducing the parallel runtime to a constant when $\ell = O(1)$ for fixed
$\Delta$ and per-block error. However, as in teleportation-based computation
and entanglement-downloading
schemes~\cite{gottesman1999demonstrating,cocciaretto2026cavity,han2026downloading},
relying on offline-prepared non-classical inputs merely shifts complexity from
online execution to offline state preparation. Without an encoder-independent
lower bound, it remains unclear whether improved circuit synthesis, alternative
native gate sets, or initial resource states can avoid exponential scaling
in $\ell$.

From an information-theoretic perspective, the maximum-entropy property of
thermal states and energy-constrained bosonic capacity
bounds~\cite{caves1994quantum,holevo2001evaluating} already imply a mean photon
number of $\Omega(m 2^{n/m})$ for exact ($\varepsilon = 0$) or asymptotic
noiseless transmission; however, extending these bounds to one-shot recovery at
constant error $\varepsilon > 0$ via standard entropy
continuity~\cite{winter2016tight} weakens the exponent. To the best of our
knowledge, the closest non-asymptotic energy lower bound is due to Brenner,
Dias, and Koenig~\cite{brenner2025trading}. Using phase-space localization
arguments, they show that packing $d = 2^n$ mutually orthogonal states into $m$
bosonic modes requires at least one codeword to have total quadrature energy
$\Omega(2^{n/m})$, giving a per-mode maximum energy of $\Omega(2^{n/m}/m)$.
Related work bounds the circuit complexity of preparing a single fixed codeword
such as an approximate Gottesman--Kitaev--Preskill (GKP)
state~\cite{brenner2025complexity} and the energy cost of reversible operations
or logical gates on already-encoded
spaces~\cite{chiribella2021fundamental,jordan2017fast,brenner2025composable,brenner2026qubit,araiza2026resource}.

Here we bridge quantum Shannon
theory~\cite{wilde2013quantum,preskill2016quantum} and continuous-variable
dynamics to establish end-to-end energy and circuit-cost lower bounds for
hybrid CV-DV state transfer. By extending finite-dimensional one-shot quantum
compression~\cite{datta2013one,datta2014second} to infinite-dimensional bosonic
channels via Fock-space truncation and the gentle operator
lemma~\cite{wilde2013quantum}, we derive a non-asymptotic,
state-dependent lower bound on the mean photon number required for approximate
recovery up to entanglement-fidelity error $\varepsilon \in (0, 1)$ under any
quantum channel and any decoder (Theorem~\ref{thm:compression-energy}). For a
maximally mixed $n$-qubit input for fixed $\varepsilon$, the mean photon
number scales as $\Theta(m 2^\ell)$ at large $\ell$---ranging from
$\Theta(n)$ at constant packing density to $\Theta(2^n)$ in a single mode, with
$\ell = O(\log n)$ marking the boundary of polynomial energy
(Corollaries~\ref{cor:uniform-source-energy}
and~\ref{cor:energy-scaling-regimes}). A direct Hilbert--Schmidt refinement
preserves this exact $2^\ell$ exponent at constant error and determines the
tight asymptotic constant per mode as $m \to \infty$ for every fixed
$\ell \ge 1$, matching the lowest-energy Fock-state encoding
(Proposition~\ref{prop:sharp-uniform-energy}).

Combining this photon-number lower bound with gate-by-gate energy-growth bounds
constrains the circuit cost of state transfer across the
three minimal unitary instruction set architectures (ISAs) of Liu et
al.~\cite{liu2026hybrid}---phase-space, Fock-space, and sideband---without
mid-circuit measurement and feed-forward. Starting from the vacuum for fixed
$\varepsilon$ and large $\ell$, faithful transfer of a maximally mixed input
requires $\Omega(m 2^\ell)$ sideband gates and $\Omega(\sqrt{m}\, 2^{\ell/2})$
total displacement amplitude in both displacement-based ISAs
(Theorem~\ref{thm:isa-transfer-complexity}). For the phase-space ISA, tracking
inter-mode photon coherence tightens the displacement bound by a factor of
$\sqrt{m}$ to $\Omega(m 2^{\ell/2})$
(Proposition~\ref{prop:phase-space-mode-factor}), whereas non-passive
Fock-space gates such as number-selective qubit rotations break this invariant.
We show this phase-space exponent is tight via
an explicit two-quadrature QSP circuit from the vacuum using $2n$ conditional
displacements and single-qubit rotations, matching both the
$\Omega(m 2^{\ell/2})$ displacement scaling and the $\Theta(m 2^\ell)$ photon
scaling up to logarithmic factors in $m/\varepsilon$
(Proposition~\ref{prop:2d-qsp-tightness}).

Extending the analysis to continuous-time control Hamiltonians with arbitrary
energy-preserving interactions and active squeezing
(cf.~\cite{idel2016an,vanluijk2025energy}), we derive exact linear-drive and
squeezing energy-growth envelopes
(Theorem~\ref{thm:drive-squeezing-envelope}). Without squeezing, the resulting
linear-drive and runtime lower bounds are achievable up to an
$\varepsilon$-dependent constant in the multi-mode regime when
energy-preserving interactions are unconstrained
(Section~\ref{sec:continuous-drives} and
Appendix~\ref{app:linear-drive-tightness}). With active squeezing, reducing the
online linear drive and initial mode energy to $\poly(n)$ at super-logarithmic
packing density ($m = o(n/\log n)$) requires integrated squeezing scaling as
$\Omega(\ell)$ (Corollary~\ref{cor:drive-time-squeezing}). Telescoping our
two-quadrature circuit with inline single-mode squeezers from the vacuum matches
this $O(\ell)$ squeezing scaling and compresses the transfer time from exponential
in $\ell$ to polynomial in $n$---scaling linearly in $\ell$ for fixed $m$ and
$\varepsilon$ up to logarithmic factors
(Proposition~\ref{prop:squeezed-loading-tightness}).

Complementing these analytic bounds, statevector benchmarks in
Hybridlane~\cite{furches2026hybridlane} (Section~\ref{sec:hybridlane-benchmarks}
and Appendix~\ref{sec:benchmarks}) evaluate native circuits up to five qubits
across all three ISAs, confirming the advantage of two-quadrature phase-space
encoding, near-optimal Fock-space energy cost, and sideband synthesis overhead.
Adding inline squeezing reveals a two-regime trade-off: moderate squeezing
reduces both drive amplitude and stored energy, whereas strong squeezing pushes
the drive below the squeezing-free lower bound only by inducing an antisqueezing
photon rebound that remains strictly above our invariant lower bound.

These results yield a clear architectural lesson for hybrid quantum computing,
bosonic error correction, and quantum transduction. In the super-logarithmic
packing-density regime ($m = o(n/\log n)$), squeezing-free unitary hybrid
circuits initialized in low-energy states inevitably require superpolynomial
drive amplitude, gate count, or runtime on generic inputs. Inline active
squeezing can reduce transfer time and linear-drive amplitude back to
polynomial in $n$ (Proposition~\ref{prop:squeezed-loading-tightness}), yet no
physical control protocol can reduce the $\Theta(m 2^\ell)$ final mean photon
number. Because this photon-number lower bound holds for every quantum
channel---including deterministic adaptive feed-forward and teleportation---and
because photon loss and Kerr nonlinearities worsen with photon number, scalable
transfer-based CV-DV architectures must scale physical oscillator modes
alongside transferred qubits ($\ell = O(1)$ or $\ell = O(\log n)$) rather than
encoding many qubits into a few cavities.

\section{Methods}\label{sec:methods}
\subsection{State transfer as a quantum channel}

We study the task of transferring quantum information from an $n$-qubit
register $A$ with Hilbert space $\mathcal{H}_A \cong (\CC^2)^{\otimes n} \cong \CC^d$
($d = 2^n$) into $m$ bosonic oscillator modes $B$ with full
infinite-dimensional Hilbert space
$\mathcal{H}_B \cong L^2(\RR)^{\otimes m} \cong \ell^2(\NN_0^m)$. Writing
$\mathcal{T}(X)$ for the Banach space of trace-class operators on
$\mathcal{H}_X$ with quantum states represented by positive operators of unit
trace in $\mathcal{T}(X)$, state transfer is described at the most general
level by a completely positive trace-preserving (CPTP) quantum channel
$\mathcal{E}: \mathcal{T}(A) \to \mathcal{T}(B)$. Throughout, we use standard
asymptotic notation: $O(\cdot)$ for upper bounds, $\Omega(\cdot)$ for lower
bounds, $\Theta(\cdot)$ for matching upper and lower bounds, and $o(\cdot)$ for
strictly smaller order.

In existing hybrid CV-DV state-transfer protocols
\cite{liu2025toward,bierman2026scalable}, the encoder is realized by a joint
unitary $V$ acting on $A$ and $B$ initialized in an input-independent resource
state $\sigma_{0,B}$:
\begin{equation}\label{eq:unitary-transfer}
    \mathcal{E}(\rho) = \tr_A [V (\rho \otimes \sigma_{0,B}) V^\dagger].
\end{equation}
Treating $\mathcal{E}$ as a general channel encompasses both this unitary
interface and bosonic error-correcting encodings that map logical states
$\ket{x}_A$ into oscillator codewords $\ket{x_L}_B$.

For a normalized input state $\rho$ and a CPTP map
$\mathcal{N}: \mathcal{T}(A) \to \mathcal{T}(A)$, we quantify recovery accuracy by the
entanglement fidelity \cite{schumacher1996sending,datta2014second}
\begin{equation}\label{eq:entanglement-fidelity}
    F_e(\rho, \mathcal{N})
        \coloneqq \tr[(\id_R \otimes \mathcal{N})(\psi)\psi],
\end{equation}
where $\psi \equiv \ket{\psi}\bra{\psi}$ is any purification of $\rho$ on a
reference system $R$ ($\tr_R \psi = \rho$). For
$\varepsilon \in (0, 1)$, we say that $\mathcal{E}$ achieves
$(1-\varepsilon)$-faithful transfer of the source $\rho$ if there exists a
decoding channel $\mathcal{D}: \mathcal{T}(B) \to \mathcal{T}(A)$ such that
\begin{equation}\label{eq:source-recovery}
    F_e(\rho, \mathcal{D} \circ \mathcal{E}) \ge 1 - \varepsilon,
\end{equation}
with exact transfer ($\varepsilon = 0$) recovered in the limit
$\varepsilon \to 0^+$. Because our goal is to prove general lower bounds,
criterion~\eqref{eq:source-recovery} is intentionally weak: any unitary
transfer protocol that disentangles $A$ into a fixed state such as $\ket{0^n}$
\cite{liu2025toward,bierman2026scalable}, or meets a stronger worst-case
recovery criterion, automatically satisfies \eqref{eq:source-recovery} and
obeys every lower bound below.

\subsection{One-shot compression}

We analyze approximate state transfer through the lens of quantum data
compression. When transfer error is permitted, an encoder can discard
low-weight eigenspaces of the input state $\rho$ and compress it into a
smaller subspace, thereby lowering the energy required in the bosonic modes.

In standard quantum source coding, a pure state
$\psi_x \equiv \ket{\psi_x}\bra{\psi_x}$ is drawn with probability $p_x$ from
a source ensemble $\{p_x, \psi_x\}$ on $A$ and compressed into a
lower-dimensional memory $C$ with Hilbert space $\mathcal{H}_C \cong \CC^k$
($k < d$) up to an allowed error $\varepsilon \in (0, 1)$. In the canonical
setting of Schumacher compression
\cite{jozsa1994a,schumacher1995quantum,wilde2013quantum,preskill2016quantum},
the encoder receives $N \to \infty$ independent copies $\rho^{\otimes N}$ and
compresses them at an asymptotic rate equal to the von Neumann entropy
$H(\rho) = -\tr[\rho \log_2 \rho]$. Here,
however, a state-transfer subroutine acts on a single register in the
\emph{one-shot} regime~\cite{datta2013one,datta2014second,tomamichel2016quantum}.

Furthermore, because state transfer acts mid-algorithm on an unknown (and
potentially entangled) quantum state, we work in the \emph{blind} compression
setting
\cite{barnum1996general,horodecki1998limits,winter1999coding,barnum2001on,hayashi2002exponents,datta2014second,abdelhadi2020on}.
Here the encoder is a fixed channel
$\mathcal{E}_C: \mathcal{T}(A) \to \mathcal{T}(C)$ acting directly on
$\rho = \sum_x p_x \ket{\psi_x}\bra{\psi_x}$ without access to the classical
label $x$, in contrast to \emph{visible} compression where $x$ is provided
classically.

Following Datta and Leditzky~\cite{datta2014second}, a triple
$(\mathcal{E}_C, \mathcal{D}_C, k)$ with $1 \le k < d$ and quantum channels
$\mathcal{E}_C: \mathcal{T}(A) \to \mathcal{T}(C)$ and
$\mathcal{D}_C: \mathcal{T}(C) \to \mathcal{T}(A)$ is an
$\varepsilon$-admissible blind code for $\rho$ if
$F_e(\rho, \mathcal{D}_C \circ \mathcal{E}_C) \ge 1 - \varepsilon$. To
lower-bound the compressed dimension $k$ in a single shot, they build on the
quantum information-spectrum approach
\cite{bowen2006beyond,bowen2006quantum,nagaoka2007an,datta2009smooth,tomamichel2013a}
to define the data-processing \emph{information-spectrum relative entropy}
$D_s^\zeta(\rho \| \sigma)$ and \emph{information-spectrum entropy}
$H_s^\zeta(\rho)$ for any positive semidefinite operator $\sigma \ge 0$ on
$\mathcal{H}_A$ and smoothing parameter $\zeta \in (0, 1)$:
\begin{equation}\label{eq:info-spectrum-entropy}
\begin{aligned}
    H_s^\zeta(\rho) &\coloneqq -D_s^\zeta(\rho \| I_A), \\
    D_s^\zeta(\rho \| \sigma)
        &\coloneqq \sup \{\gamma \in \RR : \\
        &\qquad \tr[(\rho - 2^\gamma \sigma)\{\rho > 2^\gamma \sigma\}] \ge 1 - \zeta\},
\end{aligned}
\end{equation}
where $\{X > Y\}$ denotes the spectral projector onto the positive eigenspace
of $X - Y$. Intuitively, for the attaining threshold
$\gamma^* \coloneqq D_s^\zeta(\rho \| I_A)$, $2^{\gamma^*}$ is the largest
eigenvalue threshold such that the eigenvalues of $\rho$ above $2^{\gamma^*}$
retain probability mass at least $1 - \zeta$ after subtracting
$2^{\gamma^*}$. Its reciprocal $2^{H_s^\zeta(\rho)} = 2^{-\gamma^*}$
therefore acts as the effective one-shot dimension of $\rho$ at smoothing
level $\zeta$.

Theorem 5.5(ii) of Datta and Leditzky~\cite{datta2014second} lower-bounds the
compressed dimension $k$ of any $\varepsilon$-admissible blind code
($1 \le k < d$) by $\log_2 k \ge H_s^{\varepsilon + \eta}(\rho) + \log_2 \eta$
for every $\eta \in (0, 1 - \varepsilon)$. Setting
$\zeta \coloneqq \varepsilon + \eta$ and noting that
$(\zeta - \varepsilon) 2^{H_s^\zeta(\rho)} < d$ for every
$\zeta \in (\varepsilon, 1)$ (proved in the proof of
Lemma~\ref{lem:general-blind-compression}) extends this bound automatically to
$k \ge d$, giving the finite-dimensional dimension lower bound
\eqref{eq:finite-dim-converse} stated in
Lemma~\ref{lem:general-blind-compression}.

That finite-dimensional lower bound cannot be applied directly to a bosonic
state-transfer channel $\mathcal{E}: \mathcal{T}(A) \to \mathcal{T}(B)$
because the oscillator Hilbert space $\mathcal{H}_B$ is infinite-dimensional.
To bridge this gap, we project the channel output onto the $k$-dimensional
range $\mathcal{H}_C = \im(P)$ of a finite-rank orthogonal projector $P$.
Letting $\delta \coloneqq \tr[(I_B - P) \mathcal{E}(\rho)]$ denote
the probability weight of the encoded source state outside $\mathcal{H}_C$, we
define a truncated encoder $\tilde{\mathcal{E}}: \mathcal{T}(A) \to \mathcal{T}(C)$
that projects onto $\mathcal{H}_C$ and replaces the discarded weight with a
fixed state $\tau$ on $\mathcal{H}_C$, paired with the restricted decoder
$\tilde{\mathcal{D}} \coloneqq \mathcal{D}|_{\mathcal{T}(C)}$. Applying the
gentle operator lemma~\cite[Lemma~9.4.2]{wilde2013quantum}, which extends
directly to trace-class states on separable Hilbert spaces, together with
trace-distance contractivity under $\id_R \otimes \mathcal{D}$ shows that
truncation reduces the entanglement fidelity by at most $\sqrt{\delta} + \delta/2$
(Lemma~\ref{lem:truncated-compression}). Thus, if $(\mathcal{E}, \mathcal{D})$
achieves entanglement fidelity at least $1 - \varepsilon$ with
$\varepsilon \in (0, 1)$, the truncated pair
$(\tilde{\mathcal{E}}, \tilde{\mathcal{D}})$ satisfies
\eqref{eq:finite-dim-converse} with effective error
$\varepsilon' \coloneqq \varepsilon + \sqrt{\delta} + \delta/2$ whenever
$\varepsilon' < 1$, forming an $\varepsilon'$-admissible blind code for $\rho$
whenever $k < d$.

In our results, we frequently evaluate our bounds on the maximally mixed
source state $\omega = I_A/d$ for three reasons. First, when state transfer
serves as a mid-circuit subroutine on a small subsystem $A$ (where the
complementary environment dimension satisfies $d_E \gg d$)
of a typical pure global state with no global constraint biasing $A$,
canonical typicality \cite{popescu2006entanglement} implies that the
reduced state $\rho$ on $A$ is generically close to $\omega$. Second, if
a worst-case recovery guarantee is imposed on $\mathcal{E}$ (such as in the
diamond norm), bounding a single test state suffices, and $\omega$ is a
natural choice because its purification is a maximally entangled state
$\ket{\Omega}_{R A}$ whose entanglement with $R$ must be preserved across
the transfer. Finally, $\omega$ arises from the uniform ensemble with
$p_x = 1/d$ over an orthonormal basis, representing an unstructured source
that admits no meaningful compression: indeed,
$H_s^\zeta(\omega) = \log_2 d - \log_2 \zeta$, so
\eqref{eq:finite-dim-converse} as $\zeta \to 1^-$ forces
$k \ge (1 - \varepsilon) d$. By contrast, when prior structure concentrates
$\rho$ onto a smaller effective dimension $2^{H_s^\zeta(\rho)}$,
\eqref{eq:finite-dim-converse} relaxes accordingly and a smaller subspace
suffices.

\subsection{Resource requirements}

Having reduced a bosonic transfer channel to a finite-dimensional
compression code, we now connect the compressed dimension to mean photon
number and bound the gates and pulses needed to generate it. We focus on mean
photon number rather than alternative bosonic resource measures, such as
stellar rank~\cite{chabaud2020stellar,hahn2026assessing} or higher
photon-number moments~\cite{gondolf2024energy,mele2025learning}, for three
reasons. Physically, mean photon number directly governs leading
excitation-loss rates~\cite{michael2016new} and lower-bounds higher-order
nonlinearities such as Kerr shifts. Mathematically, requiring only a finite
first moment is weaker than constraining higher moments---and automatically
lower-bounds every higher moment by Jensen's inequality---while still
sufficing for Fock-space truncation and exact energy-growth bounds.
Finally, non-Gaussianity measures such as stellar rank are invariant under all
Gaussian unitaries~\cite{chabaud2020stellar} and therefore cannot constrain
displacement amplitudes, active squeezing, or Gaussian drive energy; we leave
stellar-rank and higher-moment refinements to future work.

Let $a_j, a_j^\dagger$ ($j = 1, \dots, m$) denote the bosonic annihilation
and creation operators on mode $j$, obeying
$[a_j, a_{j'}^\dagger] = \delta_{j j'}$, with mode number operator
$\hat{n}_j \coloneqq a_j^\dagger a_j$ and total photon number operator
$\hat{N} \coloneqq \sum_{j=1}^m \hat{n}_j$; throughout, hats distinguish
unbounded bosonic observables ($\hat{n}_j$, $\hat{N}$, $\hat{x}$, $\hat{p}$)
from scalar indices and coordinates. We write $E_\rho \coloneqq \tr[\hat{N} \mathcal{E}(\rho)]$ for the mean photon
number of the encoded state (allowing $E_\rho = \infty$ if the Fock-basis sum
diverges). For each integer
$q \in \ZZ_{\ge 0}$, we define the Fock-cutoff projector
\begin{equation*}
    \Pi_q \coloneqq \sum_{\substack{\mathbf{n} \in \NN_0^m \\ \sum_{j=1}^m n_j \le q}}
    \ket{\mathbf{n}}\bra{\mathbf{n}},
\end{equation*}
which projects onto the $(\le q)$-photon subspace and has rank
$k_q = \binom{q + m}{m}$.

Because $\hat{N} \ge (q + 1)(I_B - \Pi_q)$, choosing the truncation projector
$P = \Pi_q$ yields the tail bound $\delta \le E_\rho / (q + 1)$ by Markov's
inequality. Combining this with
\eqref{eq:finite-dim-converse} gives Theorem~\ref{thm:compression-energy},
which already captures the exact exponential scaling in $n/m$ using only the
first moment. On the maximally mixed input $\omega$,
Proposition~\ref{prop:sharp-uniform-energy} replaces single-cutoff Markov
truncation with the exact identity $\hat{N} = \sum_{q=0}^\infty (I_B - \Pi_q)$
to recover the tight asymptotic per-mode energy constant.

To translate energy lower bounds into gate-count and runtime lower bounds,
we must bound how rapidly a quantum circuit or pulse schedule can increase
the mean photon number. For arbitrary bosonic gate sets, characterizing
energy growth is difficult and in general open
\cite{chabaud2025bosonic,rudolph2026a}, and deciding whether a circuit
produces finite energy can be formally undecidable \cite{rudolph2025energy}.
In standard continuous-variable models with polynomial Hamiltonians
\cite{lloyd1999quantum}, alternating Gaussian and cubic or higher-degree
non-Gaussian gates can produce doubly exponential energy growth
\cite{chabaud2025bosonic,rudolph2025energy} or finite-time infinite energy
blowups \cite{rudolph2025energy}. Reordering gates can also drastically alter
output energy, motivating refined models of continuous-variable quantum
computation \cite{rudolph2026a}. Within the physically motivated hybrid oscillator-qubit instruction sets of Liu
et al.~\cite{liu2026hybrid} without mid-circuit measurement and feed-forward,
however, we can bound energy growth analytically. Specifically, for a unitary
transfer channel~\eqref{eq:unitary-transfer} with $V = V_L \dots V_1$ and
initial mode energy $E_0 = \tr(\hat{N}\sigma_{0,B}) < \infty$, we analyze three
reduced hybrid CV-DV ISAs:
\begin{itemize}
\item \textbf{Phase-space ISA:}
  $\{R_\varphi(\theta),\ \mathrm{BS}(\theta, \varphi),\ \mathrm{CD}(\beta)\}$,
  combining single-qubit rotations, passive beam splitters, and conditional
  displacements.
\item \textbf{Fock-space ISA:}
  $\{\mathrm{SQR}(\boldsymbol{\theta}, \boldsymbol{\varphi}),\ \mathrm{BS}(\theta, \varphi),\ D(\alpha)\}$,
  combining number-selective qubit rotations, passive beam splitters, and
  unconditional displacements.
\item \textbf{Sideband ISA:}
  $\{R_\varphi(\theta),\ \mathrm{BS}(\theta, \varphi),\ \mathrm{JC}(\theta, \varphi)\}$,
  combining single-qubit rotations, passive beam splitters, and red-sideband
  Jaynes--Cummings gates.
\end{itemize}
These baseline ISAs omit direct
two-qubit gates on register $A$ (reflecting architectures where qubits couple
only through shared oscillator modes). Our analytic lower bounds do not depend
on this omission, however: any multi-qubit unitary $U_A \otimes I_B$
commutes with every $a_j$, $\hat{N}$, and $\Pi_q$, so allowing arbitrary free
multi-qubit gates on $A$ leaves Lemma~\ref{lem:isa-energy-growth},
Theorem~\ref{thm:isa-transfer-complexity}, and
Proposition~\ref{prop:phase-space-mode-factor} strictly unchanged (it affects
only concrete circuit synthesis, as seen for the sideband ISA in
Section~\ref{sec:hybridlane-benchmarks}).

To bound how rapidly $V = V_L \dots V_1$ can raise the mean photon number from
$E_0$ to $E_\rho$, we track $\hat{N}$ in the Heisenberg picture. Single-qubit
rotations,
$\mathrm{SQR}$, and passive beam splitters commute with $\hat{N}$ and leave the
mean photon number unchanged. By contrast, a displacement gate $U$ on mode $j$
shifts $a_j \mapsto U^\dagger a_j U = a_j + C$, with $C = \beta Z_r$ for
$\mathrm{CD}(\beta)$ and $C = \alpha I$ for $D(\alpha)$, transforming the mode
number operator as
\begin{equation}
    U^\dagger \hat{n}_j U = \hat{n}_j + a_j^\dagger C + C^\dagger a_j + C^\dagger C.
\end{equation}
By Cauchy--Schwarz, $\sqrt{E}$ grows by at most $\norm{C}_{\mathrm{op}}$ per
gate ($\abs{\beta}$ or $\abs{\alpha}$, where $\norm{\cdot}_{\mathrm{op}}$ is
the operator norm). A sideband gate $\mathrm{JC}(\theta, \varphi)$ instead
exchanges at most one excitation between a qubit and a mode, raising both the
mean photon number and the maximum Fock support by at most one per gate
(Lemma~\ref{lem:isa-energy-growth}). Combining these growth bounds with
Theorem~\ref{thm:compression-energy} yields the displacement and gate-count
lower bounds of Theorem~\ref{thm:isa-transfer-complexity}.

Finally, to capture continuous-time pulse schedules, arbitrary
energy-conserving interactions, and active squeezing, we consider unitary
dynamics $\dot{\rho}(t) = -i[H(t), \rho(t)]$ ($\hbar = 1$) generated by
\begin{equation}\label{eq:methods-hamiltonian}
\begin{aligned}
    H(t) ={}& H_0(t)
        + \sum_{j=1}^m (F_j(t) a_j^\dagger + F_j(t)^\dagger a_j) \\
        &+ \frac{i}{2} \sum_{j,j'=1}^m (K_{j j'}(t) a_j^\dagger a_{j'}^\dagger
            - K_{j j'}^*(t) a_j a_{j'}).
\end{aligned}
\end{equation}
Here $H_0(t)$ is any energy-conserving interaction commuting with $\hat{N}$,
encompassing dispersive couplings, $\mathrm{SQR}$ and $\mathrm{SNAP}$ gates,
and passive or conditional beam splitters. The bounded qubit operators $F_j(t)$
drive linear displacements, with aggregate strength
$\norm{F(t)} \coloneqq (\sum_{j=1}^m \norm{F_j(t)}_{\mathrm{op}}^2)^{1/2}$ and
integrated drive $\Lambda(T) \coloneqq \int_0^T \norm{F(s)} \dd{s}$, while the
symmetric matrix $K(t) = K(t)^\top \in \CC^{m \times m}$ generates single- and
two-mode squeezing with integrated strength
$R(T) \coloneqq \int_0^T \norm{K(s)}_{\mathrm{op}} \dd{s}$.

\begin{figure*}[t]
\centering
\includegraphics[width=\textwidth]{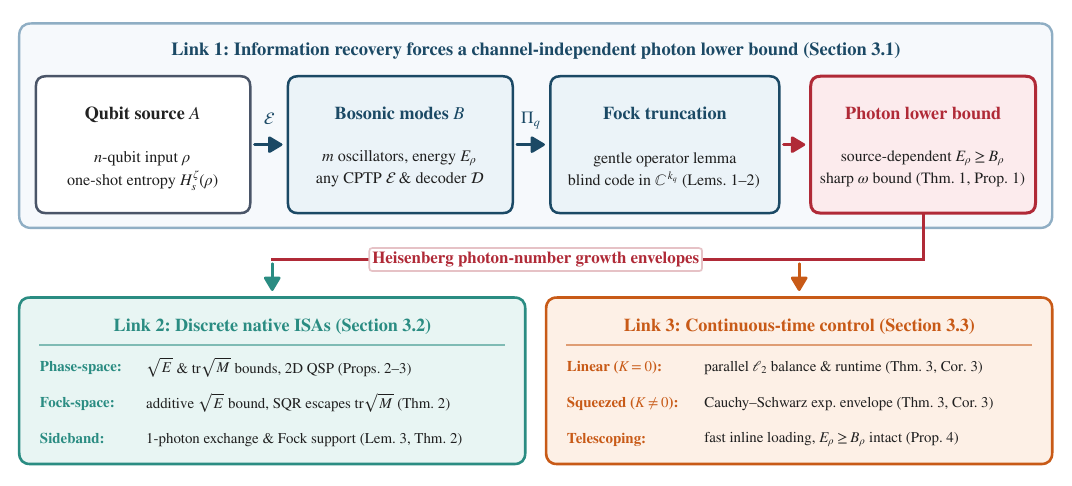}
\caption{Three-link proof architecture for qubit-to-oscillator state transfer.
In Link~1 (Section~\ref{sec:results}), projecting the $m$-mode output of any
quantum channel $\mathcal{E}$ onto the $(\le q)$-photon Fock subspace reduces
approximate recovery to a finite-dimensional blind compression code, yielding
the channel-independent photon-number lower bound $E_\rho \ge B_\rho$ (sharpened on
$\omega$ via a Hilbert--Schmidt split in
Proposition~\ref{prop:sharp-uniform-energy}). Energy-growth bounds
then map this energy lower bound into gate-budget bounds across the three
minimal hybrid ISAs (Link~2) and into continuous-time runtime and
active-squeezing trade-offs (Link~3), whose exact inequalities and scalings are
summarized in Table~\ref{tab:bounds-summary}.}
\label{fig:pipeline}
\end{figure*}

Along any finite-energy trajectory obeying the Heisenberg equation of motion
$\dv{E}{t} = i\expval{[H(t), \hat{N}]}$ for
$E(t) \coloneqq \tr[(I_A \otimes \hat{N})\rho(t)]$
(cf.~\cite{vanluijk2025energy}), $H_0(t)$ contributes nothing, the linear drive
increases $\sqrt{E(t)}$ at most additively by $\Lambda(T)$, and squeezing
amplifies $\sqrt{E(t) + m/2}$ at most exponentially as $e^{R(T)}$
(Theorem~\ref{thm:drive-squeezing-envelope} and
Corollary~\ref{cor:drive-time-squeezing}). Together, this reduction to one-shot
blind compression and these discrete- and continuous-time growth bounds yield
the results of Section~\ref{sec:results}, summarized in
Figure~\ref{fig:pipeline}.

\section{Results}\label{sec:results}
We present our energy, gate-complexity, and continuous-time drive lower
bounds for qubit-to-oscillator state transfer, deferring all proofs to
Appendix~\ref{sec:proofs}. Throughout, we assume all initial oscillator states
have finite mean photon number $E_0 < \infty$.

\subsection{Source-dependent and uniform energy lower bounds}

We first derive our energy lower bounds for an arbitrary state-transfer channel
(proofs in Appendix~\ref{app:proofs-energy}). Projecting the oscillator
output onto a finite-dimensional subspace yields a finite-dimensional blind
compression code whose entanglement fidelity decreases by an amount
controlled by the tail probability outside the subspace.

\begin{restatable}[Subspace truncation of a transfer channel]{lemma}{lemTruncatedCompression}\label{lem:truncated-compression}
Let $\mathcal{E}: \mathcal{T}(A) \to \mathcal{T}(B)$ and
$\mathcal{D}: \mathcal{T}(B) \to \mathcal{T}(A)$ be CPTP channels between a
$d$-dimensional system $A$ and a separable Hilbert space $\mathcal{H}_B$. For a
source state $\rho$ on $A$, a nonzero finite-rank orthogonal projector $P$ on
$\mathcal{H}_B$ with range $\mathcal{H}_C \coloneqq \im(P)$, and any fixed
state $\tau$ on $C$, let $\delta \coloneqq \tr[(I_B - P)\mathcal{E}(\rho)]$.
Then the truncated encoder
$\tilde{\mathcal{E}}(X) \coloneqq P \mathcal{E}(X) P + \tr[(I_B - P)\mathcal{E}(X)]\tau$
and restricted decoder $\tilde{\mathcal{D}} \coloneqq \mathcal{D}|_{\mathcal{T}(C)}$
are CPTP channels satisfying
\begin{equation}
F_e(\rho, \tilde{\mathcal{D}} \circ \tilde{\mathcal{E}})
\ge F_e(\rho, \mathcal{D} \circ \mathcal{E}) - \sqrt{\delta} - \frac{\delta}{2}.
\end{equation}
\end{restatable}

Next, we apply the one-shot blind source compression results of Ref.~\cite{datta2014second} to lower-bound the dimension $k$ of any
finite-dimensional memory in terms of the information-spectrum entropy
$H_s^\zeta(\rho)$.

\begin{restatable}[One-shot blind compression dimension bound]{lemma}{lemGeneralBlindCompression}\label{lem:general-blind-compression}
Let $\mathcal{E}_C: \mathcal{T}(A) \to \mathcal{T}(C)$ and
$\mathcal{D}_C: \mathcal{T}(C) \to \mathcal{T}(A)$ be CPTP channels with
$\dim \mathcal{H}_A = d \ge 1$ and $\dim \mathcal{H}_C = k \ge 1$. If
$F_e(\rho, \mathcal{D}_C \circ \mathcal{E}_C) \ge 1 - \varepsilon$ for a state
$\rho$ on $A$ and $\varepsilon \in (0, 1)$, then for every
$\zeta \in (\varepsilon, 1)$,
\begin{equation}\label{eq:finite-dim-converse}
k \ge (\zeta - \varepsilon) 2^{H_s^\zeta(\rho)}.
\end{equation}
Moreover, for $\rho = \omega = I_A/d$, we have
$H_s^\zeta(\omega) = \log_2 d - \log_2 \zeta$ for every $\zeta \in (0, 1)$, and
hence $k \ge (1 - \varepsilon) d$.
\end{restatable}

Combining Lemma~\ref{lem:truncated-compression} on the $q$-photon Fock cutoff
subspace with Lemma~\ref{lem:general-blind-compression} yields our general
source-dependent energy lower bound.

\begin{restatable}[Source-dependent energy lower bound]{theorem}{thmCompressionEnergy}\label{thm:compression-energy}
If a channel $\mathcal{E}: \mathcal{T}(A) \to \mathcal{T}(B)$ achieves
$(1 - \varepsilon)$-faithful transfer of a source state $\rho$ on $A$ for some
$\varepsilon \in (0, 1)$, then its encoded mean photon number $E_\rho$ satisfies
\begin{equation}\label{eq:compression-energy-sup}
E_\rho \ge B_\rho \coloneqq \frac{1}{4} \sup_{q \in \ZZ_{\ge 0},\, \zeta \in (\varepsilon, 1)}
(q + 1)\left[\zeta - \varepsilon - \binom{q + m}{m} 2^{-H_s^\zeta(\rho)}\right]_+^2,
\end{equation}
where $[x]_+ \coloneqq \max(x, 0)$. In particular, for every $\zeta \in (\varepsilon, 1)$,
\begin{equation}
E_\rho \ge \frac{(\zeta - \varepsilon)^2}{16}
\left[\left(\frac{(\zeta - \varepsilon) m!}{2}\, 2^{H_s^\zeta(\rho)}\right)^{\frac{1}{m}} - m\right]_+.
\end{equation}
\end{restatable}

Evaluating Theorem~\ref{thm:compression-energy} on the maximally mixed state
$\omega = I_A/d$ yields the operational energy requirement for arbitrary-input
state transfer and for mid-circuit states in entangling quantum algorithms.

\begin{restatable}[Uniform-source energy lower bound]{corollary}{corUniformSourceEnergy}\label{cor:uniform-source-energy}
Under the hypotheses of Theorem~\ref{thm:compression-energy} with
$\rho = \omega = I_A/d$,
\begin{equation}\begin{aligned}
E_\omega \ge B_\omega &= \frac{1}{4} \sup_{q \in \ZZ_{\ge 0}}
(q + 1)\left[1 - \varepsilon - \frac{\binom{q + m}{m}}{d}\right]_+^2 \\
&\ge \frac{(1 - \varepsilon)^2}{16}
\left[\left(\frac{(1 - \varepsilon) m!\, d}{2}\right)^{\frac{1}{m}} - m\right]_+.
\end{aligned}\end{equation}
\end{restatable}

\subsubsection{Energy scaling with qubits per mode}

At fixed $\varepsilon$ and $m$, the second bound in
Corollary~\ref{cor:uniform-source-energy} scales as $\Omega(d^{1/m})$ as
$d \to \infty$ (or $\Omega(2^{n/m})$ for $d = 2^n$). To compare architectures
where the number of modes $m$ grows with the number of logical qubits $n$, set
$d = 2^n$, fix $\varepsilon \in (0, 1)$, and write
\begin{equation}\label{eq:Bnm-def}\begin{aligned}
\ell&\coloneqq\frac{n}{m}, \quad a\coloneqq 1-\varepsilon,
\quad \\
B_{n,m}&\coloneqq\frac{1}{4} \sup_{q \in \ZZ_{\ge 0}}
(q+1)\left[a-\frac{\binom{q+m}{m}}{2^n}\right]_+^2,
\end{aligned}\end{equation}
so that $E_\omega \ge B_{n,m}$. Focusing on $1 \le m \le n$ ($\ell \ge 1$), we
characterize the asymptotic behavior of $B_{n,m}$ using the single-mode bosonic
entropy function
\begin{equation}\label{eq:bosonic-entropy}
g(x)\coloneqq(1+x)\log_2(1+x)-x \log_2 x
\end{equation}
for $x > 0$ (with $g(0) \coloneqq 0$), which increases strictly from $0$ to
$\infty$ on $[0, \infty)$.

\begin{restatable}[Asymptotic and uniform energy scaling regimes]{corollary}{corEnergyScalingRegimes}\label{cor:energy-scaling-regimes}
With $B_{n,m}$ and $g$ defined by \eqref{eq:Bnm-def} and
\eqref{eq:bosonic-entropy}:
\begin{enumerate}
\item \textbf{Fixed qubits per mode:} Fix $a \in (0, 1)$ and
$\ell \in [1, \infty)$, and let $x_\ell > 0$ be the unique solution to
$g(x_\ell) = \ell$. Along any sequence of positive integers $(n, m)$ with
$m \to \infty$ and $n/m \to \ell$,
\begin{equation}\begin{aligned}
B_{n,m} &= \left(\frac{a^2}{4} + o(1)\right) m x_\ell \\
&= \left(a^2 \frac{x_\ell}{4 \ell} + o(1)\right) n.
\end{aligned}\end{equation}
Moreover, $x_\ell = 2^\ell/e - 1/2 + O(2^{-\ell})$ as $\ell \to \infty$.
\item \textbf{Single-mode endpoint:} For fixed $a \in (0, 1)$ and $m = 1$, as
$n \to \infty$,
\begin{equation}
B_{n,1} = \left(\frac{a^3}{27} + o(1)\right) 2^n.
\end{equation}
\item \textbf{Uniform high-density scaling:} Uniformly over $a \in (0, 1)$ and
all integers $n, m \ge 1$ satisfying $n/m \ge \log_2(4 e / a)$,
\begin{equation}\label{eq:uniform-large-ell}
\frac{a^3}{64 e}\, m 2^{n/m} \le B_{n,m} \le \frac{a^2}{4}\, m 2^{n/m}.
\end{equation}
\end{enumerate}
\end{restatable}

A simple per-mode Fock-state encoding already matches the scaling of
Corollary~\ref{cor:energy-scaling-regimes} up to constant factors: partitioning
$n$ qubits into $m$ blocks of $\ell = n/m$ qubits and mapping each block's
computational basis to $\ket{0}, \dots, \ket{2^\ell - 1}$ in one mode achieves
exact recovery with mean photon number
$E_{\mathrm{block}} = m(2^\ell - 1)/2 = n(2^\ell - 1)/(2\ell)$ on $\omega$ (and
$E_{\mathrm{block}} \le m(2^{\ceil{\ell}} - 1)/2$ for noninteger $\ell$),
compared to Item~1's large-$\ell$ lower-bound coefficient
$\lim_{\ell \to \infty} \lim_{m \to \infty} B_{\floor{m\ell},m}/(m 2^\ell) = a^2/(4e)$.

To close this constant-factor gap on the maximally mixed source $\omega$, a
direct Hilbert--Schmidt subspace split bypasses the trace-distance overhead of
Lemma~\ref{lem:truncated-compression} and pins down the exact asymptotic
multi-mode constant at every fixed $\ell \ge 1$.

\begin{restatable}[Sharpened uniform-source energy bound and exact multi-mode constant]{proposition}{propSharpUniformEnergy}\label{prop:sharp-uniform-energy}
Fix $\varepsilon \in (0, 1)$ (with $a = 1 - \varepsilon$).
\begin{enumerate}
\item \textbf{Subspace tail and energy bounds:} For any channels $\mathcal{E}$,
$\mathcal{D}$ and any finite-rank orthogonal projector $P$ on $\mathcal{H}_B$
of rank $k$, the tail weight
$\delta \coloneqq \tr[(I_B - P)\mathcal{E}(\omega)]$ satisfies
\begin{equation}\label{eq:hs-subspace-tail}
\sqrt{F_e(\omega, \mathcal{D} \circ \mathcal{E})} \le \frac{k}{d} + \sqrt{\delta}.
\end{equation}
Consequently, if $\mathcal{E}$ achieves $(1 - \varepsilon)$-faithful transfer
of $\omega$, then
\begin{equation}\label{eq:sharp-uniform-floor}
E_\omega \ge B_{n,m}^{\mathrm{sharp}} \coloneqq \sum_{q=0}^{\infty} \left[\sqrt{a} - \frac{\binom{q+m}{m}}{2^n}\right]_+^2.
\end{equation}
\item \textbf{Achievability and exact multi-mode constant:} Let
$E_{\min}(n, m, \varepsilon)$ be the infimum of $E_\omega$ over all
$(1 - \varepsilon)$-faithful transfer channels on $\omega$, and let
$E_{\mathrm{pack}}(n, m)$ be the average total photon number of the $2^n$
lowest-energy $m$-mode Fock states. There exists a vacuum-initialized unitary
transfer channel~\eqref{eq:unitary-transfer} ($\sigma_{0,B} = \ket{0^m}\bra{0^m}$)
and decoder $\mathcal{D}$ achieving $F_e(\omega, \mathcal{D} \circ \mathcal{E}) > a$
with $E_\omega = a\, E_{\mathrm{pack}}(n, m)$. In particular, for any fixed
$\ell \in [1, \infty)$ with $x_\ell > 0$ uniquely solving $g(x_\ell) = \ell$,
\begin{equation}\label{eq:exact-multimode-constant}
\lim_{\substack{m \to \infty \\ n/m \to \ell}} \frac{E_{\min}(n, m, \varepsilon)}{m}
= \lim_{\substack{m \to \infty \\ n/m \to \ell}} \frac{B_{n,m}^{\mathrm{sharp}}}{m}
= (1 - \varepsilon) x_\ell.
\end{equation}
\end{enumerate}
\end{restatable}

Proposition~\ref{prop:sharp-uniform-energy} pins down the exact photon cost of
uniform-source state transfer across packing regimes. In the many-mode limit at
fixed $\ell \ge 1$, it closes the constant-factor gap of
Corollary~\ref{cor:energy-scaling-regimes}, showing that no protocol can beat
the $(1 - \varepsilon)$-faithful lowest-energy Fock-state encoding. Even at one qubit per mode ($\ell = 1$), encoding each qubit independently into
$\{\ket{0}, \ket{1}\}$ uses $0.5$ photons per qubit on $\omega$. By contrast,
solving $g(x_1) = 1$ gives $x_1 \approx 0.29$, so
\eqref{eq:exact-multimode-constant} lowers the optimal cost to
$(1 - \varepsilon) x_1 \approx 0.29(1 - \varepsilon)$ photons per qubit by
using joint multi-mode Fock states with lower total photon number. Combined with the per-mode upper bound
$E_{\mathrm{block}} \le m(2^{\ceil{\ell}} - 1)/2$, this places the boundary of
polynomial energy at $\ell = O(\log n)$, with exponential scaling
$\Theta(2^{n/m})$ at fixed $m$ and $\Theta(2^n)$ at the single-mode endpoint
$m = 1$ (where \eqref{eq:sharp-uniform-floor} also sharpens
Corollary~\ref{cor:energy-scaling-regimes}'s prefactor by roughly an order of
magnitude).

Two comparisons clarify how Theorem~\ref{thm:compression-energy} and
Proposition~\ref{prop:sharp-uniform-energy} improve on prior bounds. First, for
exact recovery ($\varepsilon = 0$), subadditivity, thermal-state entropy
maximization~\cite{caves1994quantum,holevo2001evaluating,wilde2013quantum}
($H(\mathcal{E}(\omega)) \le m g(E_\omega/m)$), and coherent-information data
processing already yield $E_\omega \ge m x_\ell$. Extending that argument to
constant error $\varepsilon > 0$ via standard von Neumann entropy
continuity~\cite{winter2016tight}, however, loses $O(\sqrt{\varepsilon}) n$
bits and degrades the exponent from $2^\ell$ to
$2^{(1 - O(\sqrt{\varepsilon}))\ell}$. Our bounds
preserve the exact $2^\ell$ exponent, losing only a multiplicative prefactor
(tight to $1 - \varepsilon$ in Proposition~\ref{prop:sharp-uniform-energy}).
Second, compared with the exact worst-case quadrature lower bound of Brenner,
Dias, and Koenig~\cite{brenner2025trading} ($\Omega(2^{n/m}/m)$ per mode), our
bounds tighten the per-mode scaling by a factor of $m$ and apply to approximate
average-energy recovery.

\subsection{Energy growth and state-transfer complexity in hybrid ISAs}\label{sec:isa-complexity}

We next bound how photon number grows under the native gates of the
phase-space, Fock-space, and sideband ISAs, and combine these growth bounds
with Theorem~\ref{thm:compression-energy} to bound the cost of state transfer
(proofs in Appendix~\ref{app:proofs-isa}). For a unitary circuit
$V = V_L \cdots V_1$, we write $b_L$ for its total displacement amplitude
budget---defined as $\sum_k \abs{\beta_k}$ over all $\mathrm{CD}(\beta_k)$
gates in the phase-space ISA, or $\sum_k \abs{\alpha_k}$ over all $D(\alpha_k)$
gates in the Fock-space ISA---and $J_L$ for the number of $\mathrm{JC}$ gates
in the sideband ISA.

\begin{restatable}[Energy growth in hybrid ISAs]{lemma}{lemIsaEnergyGrowth}\label{lem:isa-energy-growth}
Let $V = V_L \cdots V_1$ be a unitary circuit on $A \otimes B$ acting on an
initial state $\rho_0$ with mean photon number
$E_0 \coloneqq \tr[(I_A \otimes \hat{N})\rho_0]$, and set
$\rho_L \coloneqq V \rho_0 V^\dagger$ and
$E_L \coloneqq \tr[(I_A \otimes \hat{N})\rho_L]$.
\begin{enumerate}
\item \textbf{Phase-space and Fock-space ISAs:} If $V$ has displacement budget
$b_L$, then
\begin{equation}
\sqrt{E_L} \le \sqrt{E_0} + b_L,
\quad E_L \le \left(\sqrt{E_0} + b_L\right)^2.
\end{equation}
\item \textbf{Sideband ISA:} If $V$ contains $J_L$ sideband gates, then
\begin{equation}
E_L \le E_0 + J_L.
\end{equation}
Moreover, if $\tr_A(\rho_0) = \ket{0^m}\bra{0^m}$, then
$(I_A \otimes \Pi_{J_L}) \rho_L (I_A \otimes \Pi_{J_L}) = \rho_L$.
\end{enumerate}
\end{restatable}

Combining Theorem~\ref{thm:compression-energy} with Lemma~\ref{lem:isa-energy-growth} yields lower
bounds on the displacement budgets and gate counts required to implement state
transfer.

\begin{restatable}[State-transfer complexity in hybrid ISAs]{theorem}{thmIsaTransferComplexity}\label{thm:isa-transfer-complexity}
Let $\mathcal{E}$ be a unitary transfer channel~\eqref{eq:unitary-transfer}
with circuit $V = V_L \cdots V_1$ and initial mode energy $E_0$ that achieves
$(1 - \varepsilon)$-faithful transfer of a source state $\rho$ on $A$, and let
$B_\rho$ be given by \eqref{eq:compression-energy-sup}.
\begin{enumerate}
\item \textbf{Phase-space and Fock-space ISAs:} If $V$ has displacement budget
$b_L$, then
\begin{equation}
b_L \ge \sqrt{E_\rho} - \sqrt{E_0} \ge \sqrt{B_\rho} - \sqrt{E_0}.
\end{equation}
\item \textbf{Sideband ISA:} If $V$ contains $J_L$ sideband gates, then
\begin{equation}
J_L \ge E_\rho - E_0 \ge B_\rho - E_0.
\end{equation}
Moreover, if $\sigma_{0,B} = \ket{0^m}\bra{0^m}$, then for every
$\zeta \in (\varepsilon, 1)$,
\begin{equation}
\binom{J_L + m}{m} \ge (\zeta - \varepsilon) 2^{H_s^\zeta(\rho)},
\end{equation}
and for $\rho = \omega$, $\binom{J_L + m}{m} \ge (1 - \varepsilon) d$.
\end{enumerate}
\end{restatable}

\subsubsection{Multi-mode scaling and coherence-matrix refinement}

On the maximally mixed source $\omega$,
Theorem~\ref{thm:isa-transfer-complexity} applies with $B_\rho = B_{n,m}$ (or
the sharpened floor $B_{n,m}^{\mathrm{sharp}}$ of
Proposition~\ref{prop:sharp-uniform-energy}). To isolate online circuit cost
from offline resource preparation, we evaluate these bounds from vacuum
($E_0 = 0$; the same asymptotics hold whenever $E_0 = o(m 2^\ell)$). Combining
Theorem~\ref{thm:isa-transfer-complexity} with the uniform scaling
$B_{n,m} = \Theta(m 2^\ell)$ (Corollary~\ref{cor:energy-scaling-regimes}) gives
$J_L = \Omega(m 2^\ell)$ sideband gates and a displacement budget
$b_L = \Omega(\sqrt{m}\, 2^{\ell/2})$ in both the phase-space and Fock-space
ISAs.

While this scalar energy bound holds across all three ISAs, the phase-space
displacement bound can be tightened by a factor of $\sqrt{m}$ at large $\ell$.
For any finite-energy mode state $\rho_B$, define the $m \times m$ coherence
matrix
\begin{equation}\label{eq:coherence-matrix}
M(\rho_B)_{j j'} \coloneqq \tr(\rho_B\, a_j^\dagger a_{j'})
\end{equation}
($1 \le j, j' \le m$), whose trace is the mean photon number $\tr M(\rho_B)$.
In the phase-space ISA, passive beam splitters act on $M(\rho_B)$ by unitary
conjugation and preserve $\tr\sqrt{M(\rho_B)}$, whereas each conditional
displacement $\mathrm{CD}(\beta)$ increases $\tr\sqrt{M(\rho_B)}$ by at most
$\abs{\beta}$. Because faithful transfer of $\omega$ forces
$\tr\sqrt{M(\mathcal{E}(\omega))}$ to grow linearly with $m$, we obtain the
following refinement.

\begin{restatable}[Mode factor in the phase-space ISA]{proposition}{propPhaseSpaceModeFactor}\label{prop:phase-space-mode-factor}
In the setting of Theorem~\ref{thm:isa-transfer-complexity} with
$\rho = \omega$, if $V$ is a phase-space ISA circuit with displacement budget
$b_L$, then its coherence matrix \eqref{eq:coherence-matrix} satisfies
\begin{equation}\begin{aligned}
b_L &\ge \tr\sqrt{M(\mathcal{E}(\omega))} - \sqrt{m E_0}, \\
\tr\sqrt{M(\mathcal{E}(\omega))} &\ge m \left[\sqrt{\frac{a^3}{34 e}} \, 2^{n/(2m)} - 1\right].
\end{aligned}\end{equation}
\end{restatable}

Thus, whenever the leading bracketed term is at least $2$ (that is,
$n/m \ge \log_2(136 e/a^3)$), subtracting $1$ leaves at least half of it,
giving $b_L \ge \sqrt{a^3/(136 e)} \, m 2^{n/(2m)}$ when starting from vacuum
($E_0 = 0$). In the Fock-space ISA, by contrast,
number-selective qubit rotations $\mathrm{SQR}$ commute with $\hat{N}$ but can
dephase off-diagonal mode coherences $M(\rho_B)_{j j'}$, which raises
$\tr\sqrt{M(\rho_B)}$ at zero budget, so this argument gives no similar bound
there.

To test whether Proposition~\ref{prop:phase-space-mode-factor}'s $\Omega(m 2^{\ell/2})$
exponent is tight inside the phase-space ISA, we construct an explicit
two-quadrature non-abelian QSP circuit that splits each block of qubits between
binary-weighted $\hat{x}$- and $\hat{p}$-shifts, mapping basis states onto a
centered two-dimensional coherent-state lattice in each target mode's phase
space rather than along a single quadrature line (explicit circuit in
Appendix~\ref{app:proofs-isa}).

\begin{restatable}[Two-quadrature non-abelian QSP tightness in the phase-space ISA]{proposition}{propTwoDQspTightness}\label{prop:2d-qsp-tightness}
For any $n \ge m \ge 1$, there exists an explicit family of phase-space ISA
circuits $\{V(\Delta)\}_{\Delta > 0}$ on $A \otimes B$, each using $2n$
conditional displacements and single-qubit rotations, such that for the
vacuum-initialized channel $\mathcal{E}$ in \eqref{eq:unitary-transfer} with
displacement budget $b_L$ and output energy $E_\omega$:
\begin{enumerate}
\item \textbf{General $m$-mode polar decoding:} For every $\varepsilon \in (0, 1)$,
setting $\Delta \coloneqq \max\bigl(8, \sqrt{32 \ln(4m/\varepsilon)}\bigr)$ and
$K \coloneqq \floor{\Delta^2/24}$, there exists an explicit $K$-level polar
decoder $\mathcal{D}_K$ (built from $K$ displaced Fock levels per mode)
achieving $F_e(\omega, \mathcal{D}_K \circ \mathcal{E}) \ge 1 - \varepsilon$
with
\begin{equation}\label{eq:2d-qsp-bounds}
b_L < m \Delta \, 2^{\ell/2}, \qquad
E_\omega < \frac{1}{8} m \Delta^2 \, 2^\ell.
\end{equation}
\item \textbf{Single-mode native inverse decoding:} When $m = 1$, for every
$\Delta > 0$ the inverse decoder
$\mathcal{D}_{\mathrm{inv}}(Y) \coloneqq \tr_B[V(\Delta)^\dagger(\ket{0^n}\bra{0^n} \otimes Y) V(\Delta)]$
satisfies
\begin{equation}\label{eq:2d-qsp-inverse-decoder}
F_e(\omega, \mathcal{D}_{\mathrm{inv}} \circ \mathcal{E})
\ge \left[1 - \frac{\pi^2}{3\Delta^2} - \frac{\pi^4}{9\Delta^4}\right]_+^2.
\end{equation}
In particular, for every $\varepsilon \in (0, 1)$, setting
$\Delta = \pi/\sqrt{\varepsilon}$ yields
$F_e(\omega, \mathcal{D}_{\mathrm{inv}} \circ \mathcal{E}) > 1 - \varepsilon$
with $b_L < \frac{3\pi}{4}\varepsilon^{-1/2} 2^{n/2}$.
\end{enumerate}
\end{restatable}

Together, Propositions~\ref{prop:phase-space-mode-factor}
and~\ref{prop:2d-qsp-tightness} pin down the optimal scaling of state transfer
in the phase-space ISA in both $m$ and $\ell$: the two-quadrature circuit
matches Proposition~\ref{prop:phase-space-mode-factor}'s $\Omega(m 2^{\ell/2})$
displacement lower bound and Corollary~\ref{cor:energy-scaling-regimes}'s
$\Omega(m 2^\ell)$ energy lower bound, up to the spacing factors
$\Delta = O(\sqrt{\ln(4m/\varepsilon)})$ in budget and $\Delta^2$ in energy.
Packing each mode's $2^\ell$ codewords across both $\hat{x}$ and $\hat{p}$ cuts
the exponential displacement scaling of one-dimensional QSP
protocols~\cite{liu2025toward,bierman2026scalable} from $2^\ell$ to $2^{\ell/2}$
(and energy from $2^{2\ell}$ to $2^\ell$), isolating their extra factor as the
cost of aligning codewords along one quadrature for a single-step passive QFT.
Moreover, while $\mathcal{D}_K$ in Item~1 is an abstract CPTP decoder, Item~2
shows for $m = 1$ that simply running the encoder in reverse ($V(\Delta)^\dagger$
on a fresh $\ket{0^n}$ register) decodes natively within the phase-space ISA
with the same $2^{n/2}$ scaling, trading $\sqrt{\ln(1/\varepsilon)}$ error
dependence for $\varepsilon^{-1/2}$.

\subsection{Continuous-time drives, runtime, and squeezing trade-off}\label{sec:continuous-drives}

To lift the discrete, squeezing-free gate bounds of
Section~\ref{sec:isa-complexity} to physical evolution time and active
squeezing, we analyze the continuous-time control Hamiltonian
\eqref{eq:methods-hamiltonian} with integrated linear drive $\Lambda(T)$ and
integrated squeezing $R(T)$. Without squeezing ($K = 0$), bounded linear drives
still require exponential runtime even with arbitrary energy-preserving
interactions $H_0(t)$. Adding active squeezing ($K \ne 0$) overcomes this
runtime lower bound with $O(\ell)$ integrated squeezing, reducing the transfer
time to polynomial in $n$ while requiring the exponential energy of
Theorem~\ref{thm:compression-energy}.

\begin{restatable}[Continuous-time drive and squeezing envelope]{theorem}{thmDriveSqueezingEnvelope}\label{thm:drive-squeezing-envelope}
Consider a trajectory $\rho(t)$ on $A \otimes B$ generated by the control
Hamiltonian \eqref{eq:methods-hamiltonian} on $[0, T]$ with
$\norm{F(\cdot)}, \norm{K(\cdot)}_{\mathrm{op}} \in L^1([0, T])$. Suppose
$E(t)$ is finite and absolutely continuous on $[0, T]$ with $E(0) \le E_0$, and
obeys $\dv{E}{t} = i\expval{[H(t), \hat{N}]}$ almost everywhere on $[0, T]$ as
a quadratic form on $\dom(\hat{N}^{1/2})$.
\begin{enumerate}
\item \textbf{Linear drives without squeezing ($K(t) = 0$ almost everywhere):}
\begin{equation}
\sqrt{E(T)} \le \sqrt{E_0} + \Lambda(T).
\end{equation}
\item \textbf{General squeezing drives:}
\begin{equation}\begin{aligned}
\sqrt{E(T) + \frac{m}{2}} &\le e^{R(T)}
\biggl(\sqrt{E_0 + \frac{m}{2}} \\
&\quad + \int_0^T e^{-R(t)} \norm{F(t)} \dd{t}\biggr).
\end{aligned}\end{equation}
\end{enumerate}
\end{restatable}

\begin{restatable}[Runtime lower bound and squeezing tradeoff]{corollary}{corDriveTimeSqueezing}\label{cor:drive-time-squeezing}
Suppose an evolution generated by \eqref{eq:methods-hamiltonian} on $[0, T]$
satisfies Theorem~\ref{thm:drive-squeezing-envelope} from
$\rho(0) = \rho \otimes \sigma_{0,B}$ with initial mode energy at most $E_0$,
and implements $(1 - \varepsilon)$-faithful transfer of $\rho$ via
$\mathcal{E}(\rho) = \tr_A[\rho(T)]$, with $B_\rho$ given by
\eqref{eq:compression-energy-sup}.
\begin{enumerate}
\item \textbf{Squeezing-free runtime bound:} If $K(t) = 0$ almost everywhere
and $\norm{F_j(t)}_{\mathrm{op}} \le g$ for some $g > 0$, all
$j \in \{1, \dots, m\}$, and almost every $t \in [0, T]$, then
\begin{equation}
g T \ge \frac{\sqrt{E_\rho} - \sqrt{E_0}}{\sqrt{m}}
\ge \frac{\sqrt{B_\rho} - \sqrt{E_0}}{\sqrt{m}}.
\end{equation}
\item \textbf{Squeezing-drive tradeoff:} For arbitrary $K$, $R(T)$ and
$\Lambda(T)$ satisfy
\begin{equation}\label{eq:squeeze-tradeoff}
\begin{aligned}
e^{R(T)} \left(\sqrt{E_0 + \frac{m}{2}} + \Lambda(T)\right) &\ge \sqrt{E_\rho + \frac{m}{2}} \\
&\ge \sqrt{B_\rho + \frac{m}{2}}.
\end{aligned}
\end{equation}
In particular, on $\rho = \omega$ at fixed $\varepsilon \in (0, 1)$, if
$E_0 = \poly(n)$ and $\Lambda(T) = \poly(n)$ as $n \to \infty$ with
$1 \le m = o(n / \log n)$, then $R(T) = \Omega(n/m)$.
\end{enumerate}
\end{restatable}

\begin{table*}[t]
\centering
\caption{Summary of proved resource lower bounds for $(1-\varepsilon)$-faithful
transfer of an $n$-qubit register into $m$ bosonic modes at packing density
$\ell = n/m$ and initial mode energy $E_0$. Scaling entries evaluate the bounds
on the maximally mixed source $\omega = I_A / 2^n$ from the vacuum ($E_0 = 0$) for
fixed $\varepsilon \in (0, 1)$ and large $\ell$; the $K \ne 0$ scaling assumes
$\Lambda(T) = \poly(n)$ and $m = o(n/\log n)$.}
\label{tab:bounds-summary}
\footnotesize
\setlength{\tabcolsep}{4pt}
\begin{tabular}{@{}lllll@{}}
\toprule
Model / ISA & Resource & Lower bound & Scaling on $\omega$ ($E_0 = 0$) & Result \\
\midrule
Arbitrary quantum channel & Mean photons $E_\rho$ & $E_\rho \ge B_\rho$ & $E_\omega = \Theta(m 2^\ell)$ & Thm.~\ref{thm:compression-energy}, Prop.~\ref{prop:sharp-uniform-energy} \\
\addlinespace[2pt]
Phase-space ISA & $\mathrm{CD}$ budget $b_L$ & $b_L \ge \sqrt{B_\rho} - \sqrt{E_0}$ & $b_L = \Omega(m 2^{\ell/2})$ & Thm.~\ref{thm:isa-transfer-complexity}, Props.~\ref{prop:phase-space-mode-factor}, \ref{prop:2d-qsp-tightness} \\
\addlinespace[2pt]
Fock-space ISA & $D$ budget $b_L$ & $b_L \ge \sqrt{B_\rho} - \sqrt{E_0}$ & $b_L = \Omega(\sqrt{m}\, 2^{\ell/2})$ & Thm.~\ref{thm:isa-transfer-complexity} \\
\addlinespace[2pt]
Sideband ISA & $\mathrm{JC}$ count $J_L$ & $J_L \ge B_\rho - E_0$ & $J_L = \Omega(m 2^\ell)$ & Thm.~\ref{thm:isa-transfer-complexity} \\
\addlinespace[2pt]
Continuous-time ($K = 0$) & Drive $\Lambda(T)$ & $\Lambda(T) \ge \sqrt{B_\rho} - \sqrt{E_0}$ & $\Lambda(T) = \Omega(\sqrt{m}\, 2^{\ell/2})$ & Thm.~\ref{thm:drive-squeezing-envelope}, Cor.~\ref{cor:drive-time-squeezing} \\
 & Runtime $g T$ & $g T \ge (\sqrt{B_\rho} - \sqrt{E_0})/\sqrt{m}$ & $g T = \Omega(2^{\ell/2})$ & \\
\addlinespace[2pt]
Continuous-time ($K \ne 0$) & Squeezing $R(T)$ & $e^{R(T)}(\sqrt{E_0+\tfrac{m}{2}}+\Lambda(T)) \ge \sqrt{B_\rho+\tfrac{m}{2}}$ & $R(T) = \Omega(\ell)$ & Thm.~\ref{thm:drive-squeezing-envelope}, Cor.~\ref{cor:drive-time-squeezing}, Prop.~\ref{prop:squeezed-loading-tightness} \\
\bottomrule
\end{tabular}
\end{table*}

Without squeezing ($K = 0$) from vacuum ($E_0 = 0$),
Corollaries~\ref{cor:drive-time-squeezing} and~\ref{cor:energy-scaling-regimes}
give $\Lambda(T) = \Omega(\sqrt{m}\, 2^{\ell/2})$ and
$g T = \Omega(2^{\ell/2})$ on $\omega$ at fixed $\varepsilon$ and large $\ell$.
When $H_0(t)$ is unconstrained, both scalings are matched up to an
$\varepsilon$-dependent factor whenever $m \ge 2$ and $\ell \le m - 1$: driving
all $m$ modes in phase prepares a coherent state of energy $O(m 2^\ell)$ in
time $T = O(2^{\ell/2}/g)$ and drive budget
$\Lambda(T) = O(\sqrt{m}\, 2^{\ell/2})$, after which a passive beam-splitter
network concentrates the energy into one mode and an energy-conserving $H_0(t)$
embeds all $2^n$ codewords inside each high-energy $N$-photon subspace
(explicit construction in Appendix~\ref{app:linear-drive-tightness}).

Outside this regime, every $N$-photon subspace is one-dimensional at $m = 1$,
and at fixed $m \ge 2$ with $\ell \gg m$ fitting $2^n$ codewords into a single
$N$-photon subspace requires $N_0 = \Omega(m 2^{m\ell/(m-1)})$ and thus a
strictly larger drive exponent. Moreover, because this construction constrains
neither the norm of $H_0(t)$ nor its compilation into native gates, it does not
upper-bound the displacement budget of circuits with few energy-conserving
gates.

Turning to active squeezing ($K \ne 0$), interleaving the two-quadrature
encoder of Proposition~\ref{prop:2d-qsp-tightness} with single-mode squeezing
pulses---so each squeezing step amplifies the preceding displacement by a
factor of two---shows that Corollary~\ref{cor:drive-time-squeezing}'s
$\Omega(\ell)$ squeezing bound is achievable up to a constant factor from
vacuum. With $H_0(t) \equiv 0$, this schedule compresses both the loading time
$T$ and the linear drive budget $\Lambda(T)$ from exponential in $\ell$ to
polynomial in $n$ across all $1 \le m \le n$ at fixed $\varepsilon$, $g$, and
$\kappa$.

\begin{restatable}[Inline squeezing achievability via telescoped two-quadrature QSP]{proposition}{propSqueezedLoadingTightness}\label{prop:squeezed-loading-tightness}
For any $n \ge m \ge 1$, $\varepsilon \in (0, 1)$, $g, \kappa > 0$, and
$\Delta \coloneqq \max\bigl(8, \sqrt{32 \ln(4m/\varepsilon)}\bigr)$, there
exists an explicit piecewise-constant pulse schedule for
\eqref{eq:methods-hamiltonian} from vacuum ($\sigma_{0,B} = \ket{0^m}\bra{0^m}$)
with total time
\begin{equation}\label{eq:squeezed-loading-time}
T = \frac{\ceil{\ell}}{2\sqrt{2}\, g}\left(\Delta + \frac{\pi}{\Delta}\right)
  + \frac{2\max\bigl(\ceil{\ell} - 2,\, 0\bigr)\ln 2}{\kappa},
\end{equation}
$H_0(t) \equiv 0$, per-mode drives $\norm{F_j(t)}_{\mathrm{op}} \le g$, and
diagonal real squeezing $\norm{K(t)}_{\mathrm{op}} \le \kappa$ on $[0, T]$,
whose trajectory satisfies Theorem~\ref{thm:drive-squeezing-envelope} and
implements the encoder unitary $V(\Delta)$ of
Proposition~\ref{prop:2d-qsp-tightness}. Paired with the polar decoder
$\mathcal{D}_K$, it achieves
$F_e(\omega, \mathcal{D}_K \circ \mathcal{E}) \ge 1 - \varepsilon$ with
$E_\omega < \frac{1}{8} m \Delta^2\, 2^\ell$ and
\begin{equation}\label{eq:squeezed-loading-bounds}
\begin{aligned}
\Lambda(T) &\le \frac{\sqrt{m}\,\ceil{\ell}}{2\sqrt{2}}\left(\Delta + \frac{\pi}{\Delta}\right), \\
R(T) &= 2\max\bigl(\ceil{\ell} - 2,\, 0\bigr)\ln 2.
\end{aligned}
\end{equation}
Equivalently, conjugating the Pauli drive pulses by single-qubit rotations
realizes $V(\Delta)$ as a discrete circuit of $2n$ conditional displacements,
single-qubit rotations, and single-mode squeezers
$S(r) \coloneqq \exp[\frac{r}{2}((a_j^\dagger)^2 - a_j^2)]$ ($r \in \RR$) with
displacement budget $b_L = \frac{n}{2\sqrt{2}}(\Delta + \frac{\pi}{\Delta})$.
\end{restatable}

Proposition~\ref{prop:squeezed-loading-tightness} constructively separates
transfer time from stored energy. Inline squeezing reduces both the exponentially
growing displacements and exponentially shrinking disentangling kicks of
Proposition~\ref{prop:2d-qsp-tightness} to $O(1)$ per gate, yet the final state
still carries $E_\omega = O(m \Delta^2 2^\ell)$ photons, matching the
$\Omega(m 2^\ell)$ lower bound up to $\Delta^2$. For $\ell \ge 2$, the intermediate
state transiently peaks at $\Theta(m \Delta^2 4^\ell)$ photons at the midpoint
between the $\hat{x}$ and $\hat{p}$ blocks before unsqueezing.

\subsection{Numerical benchmarks of native hybrid-ISA circuits}\label{sec:hybridlane-benchmarks}

Our analytic bounds in Table~\ref{tab:bounds-summary} leave open how different
ISAs separate when they share the same single-mode lower bound, how decoder
choice affects concrete circuits, and how squeezing reshapes shallow encodings.
To probe these questions at small $n$, we simulate native single-mode
state-transfer circuits in Hybridlane~\cite{furches2026hybridlane} on $\omega$
from the vacuum with target fidelity $F_e \ge 0.95$. We use parameter optimization to search
for concrete small-$n$ circuits; full circuit details, metrics, and Fock-cutoff
convergence checks appear in Appendix~\ref{sec:benchmarks} and
Table~\ref{tab:benchmark-summary}.

\begin{figure*}[t]
\centering
\includegraphics[width=\textwidth]{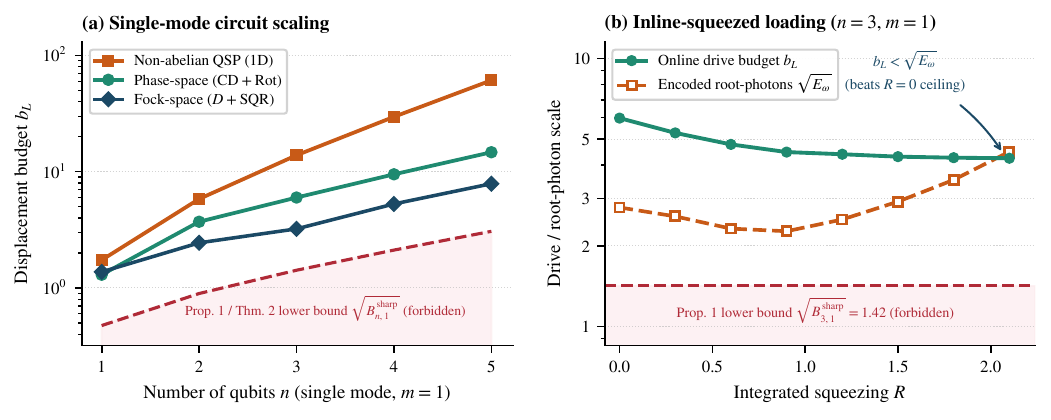}
\caption{Hybridlane~\cite{furches2026hybridlane} single-mode ($m = 1$)
native-circuit benchmarks on $\omega = I_A / 2^n$ from vacuum ($E_0 = 0$) at
$F_e \ge 0.95$ ($\varepsilon = 0.05$) against our proved lower bounds (shaded).
(a)~Displacement budget $b_L$ for numerically optimized phase-space
($\mathrm{CD} + \mathrm{Rot}$) and Fock-space ($D + \mathrm{SQR}$) circuits
compared with one-dimensional non-abelian QSP~\cite{liu2025toward} and the
shared lower bound $\sqrt{B_{n,1}^{\mathrm{sharp}}}$.
(b)~Online displacement budget $b_L$ and $\sqrt{E_\omega}$ vs.\ integrated
squeezing $R$ for the inline-squeezed $n = 3$ phase-space circuit, compared
with the invariant lower bound $\sqrt{B_{3,1}^{\mathrm{sharp}}}$.}
\label{fig:hybridlane-benchmarks}
\end{figure*}

First, native gate sets separate substantially even where our single-mode lower
bounds coincide, as shown in Figure~\ref{fig:hybridlane-benchmarks}a. At
$m = 1$, Theorem~\ref{thm:isa-transfer-complexity} and
Proposition~\ref{prop:sharp-uniform-energy} assign the same lower bound
$\sqrt{B_{n,1}^{\mathrm{sharp}}}$ to both displacement-based ISAs, yet
Fock-space circuits require roughly half the displacement budget and half the
encoded photons of phase-space circuits for $n \ge 3$. Geometrically,
$\mathrm{SQR}$ maps codewords directly onto the lowest-energy Fock
states---approaching the minimum-energy Fock encoding of mean photon number
$(2^n - 1)/2$---whereas phase-space circuits separate coherent wavepackets
across $\hat{x}$ and $\hat{p}$, with both improving sharply over
one-dimensional non-abelian QSP~\cite{liu2025toward}.

Decoder choice and qubit connectivity have comparable impact. Under its
two-level polar decoder, the two-quadrature QSP circuit of
Proposition~\ref{prop:2d-qsp-tightness} matches deeper optimized phase-space
circuits, whereas restricting it to a single-branch polar decoder roughly
doubles $b_L$ (Table~\ref{tab:benchmark-summary}). In the sideband ISA without direct
two-qubit gates, mediating multi-qubit entanglement through one cavity adds
substantial synthesis overhead beyond Theorem~\ref{thm:isa-transfer-complexity}'s
Fock-support bound $\ceil{(1 - \varepsilon) 2^n} - 1$: our circuits use
$J_L = 7$ gates versus a lower bound of $3$ at $n = 2$, and reach only
$F_e = 0.877$ at $J_L = 18$ versus a lower bound of $7$ at $n = 3$.

Finally, shallow inline-squeezed phase-space circuits exhibit a two-regime
trade-off beyond Corollary~\ref{cor:drive-time-squeezing}'s envelope and
Proposition~\ref{prop:squeezed-loading-tightness}'s interleaved-squeezing
construction (Figure~\ref{fig:hybridlane-benchmarks}b). Starting from the
$n = 3$, 18-gate phase-space circuit at $R = 0$, we interleave single-mode
squeezers up to total integrated squeezing $R$ and re-optimize at each $R$,
splitting the response at $R \approx 0.9$. Moderate squeezing ($R \le 0.9$)
reshapes the encoding to reduce both $b_L$ and $\sqrt{E_\omega}$
simultaneously. Stronger squeezing ($0.9 < R \le 2.1$) yields diminishing
reductions in $b_L$, pushing $b_L$ below $\sqrt{E_\omega}$---past the
squeezing-free bound of Lemma~\ref{lem:isa-energy-growth}---only by causing a
sharp rise in energy that nearly quadruples $E_\omega$ from its minimum while
keeping $\sqrt{E_\omega}$ strictly above the squeezing-independent lower bound
$\sqrt{B_{3,1}^{\mathrm{sharp}}} = 1.42$.

\section{Discussion}\label{sec:discussion}
\subsection{Implications for CV-DV state transfer and existing protocols}

Across arbitrary encoders and decoders, the resource cost of transferring an
$n$-qubit register into $m$ bosonic modes is governed by the qubits-per-mode
packing density $\ell = n/m$ (Corollary~\ref{cor:energy-scaling-regimes}).
Encoding a growing register into a fixed number of modes ($m = O(1)$,
$\ell = \Theta(n)$) leads to an exponential $\Omega(2^\ell)$ mean photon number
regardless of circuit synthesis, along with an exponential control cost without
squeezing. Scaling oscillator modes linearly with logical qubits
($m = \Theta(n)$, $\ell = O(1)$) lowers the energy lower bound to $\Theta(n)$---or
$\Theta(1)$ photons per mode---by shifting complexity from single-mode Fock
depth onto multi-mode operations, while logarithmic packing
($\ell = O(\log n)$) marks the upper boundary of polynomial photon number,
trading modest bosonic depth against inter-mode circuit complexity. An
algorithm can avoid this $\Omega(m 2^\ell)$ uniform-source lower bound at small
$m$ only if its input state $\rho$ is highly compressible across the smoothing
interval, requiring $H_s^\zeta(\rho) = O(m \log n)$ for every
$\zeta \in (\varepsilon, 1)$ bounded away from $\varepsilon$
(Theorem~\ref{thm:compression-energy}). As noted in Section~\ref{sec:methods},
however, generic mid-circuit reduced states on small subsystems in entangling
quantum algorithms are close to $\omega$, ruling out this escape route for
general-purpose subroutines.

Existing bosonic
encodings~\cite{liu2025toward,bierman2026scalable,bjerrum2025mapping} illustrate these trade-offs directly. Encoding
all $n$ qubits into a single oscillator ($m = 1$) so that a single passive
$\pi/2$ rotation implements a global QFT requires $\Omega(2^n)$ photons even
when the rotation is free. Distributing the register across $m = \Theta(n)$
modes reduces the mean photon number to $O(1)$ per mode, explaining why parallel
$n$-qubit-to-$m$-mode state transfer is efficient at constant packing
density~\cite{bierman2026scalable}, while shifting global QFT structure back
onto multi-mode interactions. Within the three hybrid ISAs~\cite{liu2026hybrid},
Propositions~\ref{prop:phase-space-mode-factor} and~\ref{prop:2d-qsp-tightness}
further separate protocol-specific overhead from intrinsic transfer cost: the
extra $2^{\ell/2}$ displacement factor and $2^\ell$ photon factor of
one-dimensional QSP encoders~\cite{liu2025toward,bierman2026scalable} arise from
keeping all $2^\ell$ codewords aligned on one quadrature axis for a single-step
passive QFT, whereas the underlying exponential dependence on $\ell$ remains
irreducible in these gate sets.

\subsection{Implications for hybrid QPU architecture and ISA design}

In the three hybrid ISAs of Liu et al.~\cite{liu2026hybrid}, mean photon number
grows at most quadratically with displacement amplitude and linearly with
Jaynes--Cummings gate count (Lemma~\ref{lem:isa-energy-growth}). To reduce
online linear-drive budget $\Lambda(T)$ and runtime $T$ from
$\exp(\Omega(\ell))$ to $\poly(n)$ in the high-density regime
$m = o(n / \log n)$, Corollary~\ref{cor:drive-time-squeezing} leaves a hybrid
processor three options: incorporate inline active squeezing delivering
$R(T) = \Omega(\ell)$ at $\poly(n)$ initial energy $E_0$ (achieved
constructively by Proposition~\ref{prop:squeezed-loading-tightness}), supply a
high-energy offline resource state $\sigma_{0,B}$ with
$E_0 = \Omega(m 2^\ell)$, or split the exponential factor between $E_0$ and
$e^{R(T)}$. Existing QSP-based protocols~\cite{liu2025toward,bierman2026scalable} utilize
offline-prepared resource states, but if those states are prepared from the vacuum
within the same hybrid ISAs, our lower bounds still apply---merely shifting the
exponential cost to offline state preparation.

Yet neither inline squeezing nor offline resource-state preparation reduces the
final stored mean photon number $E_\omega = \Omega(m 2^\ell)$ of
Theorem~\ref{thm:compression-energy}, which depends solely on
$\mathcal{E}(\omega)$ (as reflected in the sharp energy rise of
Figure~\ref{fig:hybridlane-benchmarks}b). Large $\ell$ therefore increases
physical error rates exponentially in $\ell$. Under a uniform per-mode loss
rate $\kappa_{\mathrm{loss}}$, the leading photon-loss rate scales with the mean
photon number as $\Omega(\kappa_{\mathrm{loss}} m 2^\ell)$~\cite{michael2016new}.
Meanwhile, unwanted self-Kerr interactions grow quadratically with mean photon
number per mode, scaling at least as $\Omega(m 2^{2\ell})$ at large $\ell$ (and up
to $\Omega(m^2 2^{2\ell})$ for all-to-all cross-Kerr couplings).

The same energy and gate constraints apply across hybrid hardware platforms,
including multimode bosonic memories, bosonic quantum random-access memory
(QRAM)~\cite{hann2019hardware,weiss2024quantum}, and sideband-controlled
acoustic, microwave, and trapped-ion
registers~\cite{liu2026hybrid,chen2023scalable,huang2026fast}. In trapped-ion
processors, exponential phonon occupation also violates the Lamb--Dicke regime and
amplifies trap anharmonicity; together, these effects explain why multimode QRAM
and vibrational dual-rail architectures remain at
$\ell \le 1$~\cite{hann2019hardware,weiss2024quantum,kang2026doubling}.
Transfer-based hybrid CV-DV processors for large-scale
algorithms~\cite{liu2025toward,bierman2026scalable,kemper2025hybrid} are thus
subject to a clear design constraint: scale the number of physical oscillator
modes $m$ with the number of transferred logical qubits ($\ell = O(1)$ or
$O(\log n)$) to keep the mean photon number per mode bounded and the occupied
Fock subspace modest.

\subsection{Implications for quantum error correction, code switching, and transduction}

Any bosonic quantum error-correcting
code~\cite{gottesman2001encoding,michael2016new,grimsmo2020quantum,royer2022encoding,brenner2025composable,brenner2026qubit}
or oscillator-qudit scheme~\cite{liu2021constructing} encoding $n$ logical
qubits into $m$ modes with error at most $\varepsilon$ against a noise channel
must in particular achieve $(1 - \varepsilon)$-faithful transfer against the
identity channel. Corollaries~\ref{cor:uniform-source-energy}
and~\ref{cor:energy-scaling-regimes} therefore establish a code-agnostic
average photon-number lower bound $E \ge B_{n,m} = \Omega(m 2^\ell)$ across all cat,
binomial, rotation-symmetric, and multimode GKP codes, complementing
single-codeword preparation bounds~\cite{brenner2025complexity} by bounding the
cost of encoding the entire $2^n$-dimensional logical subspace and showing why
packing multiple logical qubits into a single cavity exponentially accelerates
photon loss. Because transferring an $n$-logical-qubit block from a
discrete-variable code (such as a qLDPC or surface code) into $m$ bosonic modes
and transducing superconducting registers into optical or acoustic
modes~\cite{zhong2020proposal,krastanov2021optically,wu2021deterministic,zhong2022microwave,knorzer2026distributed}
both define quantum state-transfer channels, both operations are subject to the
same lower bound and must parallelize across $m = \Theta(n)$ distinct temporal,
frequency, or spatial modes to remain in the low-photon regime.

While our gate and continuous-time growth bounds
(Lemma~\ref{lem:isa-energy-growth} and
Theorem~\ref{thm:drive-squeezing-envelope}) apply to unitary control without
adaptive bosonic measurements or probabilistic heralding, the photon-number
lower bound of Theorem~\ref{thm:compression-energy} and
Proposition~\ref{prop:sharp-uniform-energy} holds far more broadly. It
constrains every quantum transfer channel (including deterministic adaptive
feed-forward) and, conditioned on success, any heralded protocol whose success
probability is independent of the input state. Teleportation-based state
transfer~\cite{gottesman1999demonstrating,wu2021deterministic,han2026downloading}
cannot circumvent this lower bound either: for any input-independent measurement
distribution with average error at most $\varepsilon$, the average teleported
$m$-mode state must still carry mean photon number at least $B_\rho$. Moreover,
when the receiver's half of the shared entangled resource already resides in
those $m$ target modes, the shared resource itself must carry at least
$B_\rho$ photons, shifting preparation cost offline without removing it.

\subsection{Outlook for hybrid CV-DV hardware and algorithms}

Determining the sharp energy constant and phase-space transfer exponent brings
a central open question for hybrid quantum computing into focus: where do CV-DV
processors achieve a genuine end-to-end algorithmic advantage once constrained
to the physically viable low-density regime ($\ell = O(1)$ or $O(\log n)$)?
Two-quadrature encoding (Proposition~\ref{prop:2d-qsp-tightness}) achieves the
optimal state-transfer exponent while foregoing the one-dimensional quadrature
structure that allows a single passive $\pi/2$ rotation to implement a one-dimensional
QFT, whereas scaling modes to $m = \Theta(n)$ reduces the mean photon number to
$O(1)$ per mode by shifting global correlations back onto multi-mode interactions. Identifying
algorithms whose native multi-mode bosonic operations outperform discrete-qubit
circuits once state transfer, decoding, and finite-time dissipation are accounted for
together, and determining the hardware-optimal packing density $\ell^*$
balancing drive limits, photon loss, and Kerr nonlinearities, remain the
primary open challenges for hybrid algorithm design.

Returning to the question posed in the Introduction, the physical cost of
crossing the qubit-oscillator interface sets a fundamental limit on transfer-based
hybrid speedups. Encoding many qubits into few oscillators leads to an
exponential mean photon number across every encoding, and although active squeezing
and two-quadrature encodings reduce avoidable runtime and gate
overheads, no control protocol can overcome this storage-energy lower bound. Scalable
CV-DV architectures therefore rely on combining low-density oscillator arrays
with native multi-mode operations---such as direct fermion-boson and gauge-field
simulation~\cite{crane2026hybrid}---that keep quantum information within bosonic
modes and minimize bulk DV-to-CV state transfer.

\begin{acknowledgments}
We thank Erik Lentz and Tim Stavenger for helpful feedback and discussions.
The authors acknowledge the use of Anthropic's Claude Opus 5 and Google's
Gemini 4 family to improve clarity and restructure arguments throughout the
manuscript. All AI-generated suggestions were thoroughly reviewed, revised,
and verified by the authors, who take full responsibility for the accuracy
and integrity of the final manuscript.
This work was supported by the U.S.\ Department of Energy under Grant No.\
DE-FOA-0003265. Pacific Northwest National Laboratory is operated by
Battelle Memorial Institute for the U.S.\ Department of Energy under
Contract No.\ DE-AC05-76RL01830. This manuscript has been cleared for
public release under PNNL-SA-229806.
\end{acknowledgments}

\bibliography{refs}

\clearpage
\appendix
\section{Proofs}\label{sec:proofs}
\subsection{Proofs of the energy lower bounds}\label{app:proofs-energy}

\lemTruncatedCompression*

\begin{proof}
We factor $\tilde{\mathcal{E}} = \mathcal{P} \circ \mathcal{E}$ through a
truncation channel $\mathcal{P}$ and bound the trace distance between the
original and truncated purified outputs. Identifying $\mathcal{T}(C)$ with the
trace-class operators on $\mathcal{H}_B$ supported in $\mathcal{H}_C = \im(P)$,
define $\mathcal{P}(X) \coloneqq P X P + \tr[(I_B - P) X]\,\tau$. Both summands
of $\mathcal{P}$ are completely positive and $\tr[\mathcal{P}(X)] = \tr(X)$
because $\tr(\tau) = 1$, so $\tilde{\mathcal{E}} = \mathcal{P} \circ \mathcal{E}$
and $\tilde{\mathcal{D}} = \mathcal{D}|_{\mathcal{T}(C)}$ are CPTP channels
through $\mathcal{H}_C$ satisfying
$\tilde{\mathcal{D}} \circ \tilde{\mathcal{E}} = \mathcal{D} \circ \mathcal{P} \circ \mathcal{E}$.

Let $\psi$ be a purification of $\rho$ on a finite-dimensional reference space
$\mathcal{H}_R \cong \CC^d$ (so $\mathcal{H}_R \otimes \mathcal{H}_B$ is
separable), put $\psi' = (\id_R \otimes \mathcal{E})(\psi)$, and write
$\Pi \coloneqq I_R \otimes P$ and $\Pi^\perp \coloneqq I_R \otimes (I_B - P)$.
Then
\begin{equation}\begin{aligned}
\psi'' &\coloneqq (\id_R \otimes \mathcal{P})(\psi') \\
&= \Pi \psi' \Pi + \underbrace{\tr_B(\Pi^\perp \psi' \Pi^\perp)}_{\chi} \otimes \tau.
\end{aligned}\end{equation}
Because $\Pi^\perp$ is an orthogonal projection and
$\tr_R(\psi') = \mathcal{E}(\rho)$, the replacement operator $\chi \ge 0$
satisfies $\tr(\chi) = \tr(\Pi^\perp \psi') = \tr[(I_B - P)\mathcal{E}(\rho)] = \delta$,
so $\norm{\chi \otimes \tau}_1 = \delta$. By the gentle operator lemma
(Wilde~\cite{wilde2013quantum}, Lemma 9.4.2, whose Cauchy--Schwarz proof extends
directly to trace-class states on separable Hilbert spaces),
$\norm{\psi' - \Pi \psi' \Pi}_1 \le 2\sqrt{\delta}$. Combining the triangle
inequality with trace-distance contractivity under $\id_R \otimes \mathcal{D}$
therefore gives
\begin{equation}\begin{aligned}
\frac{1}{2}\norm{(\id_R \otimes \mathcal{D})(\psi')
- (\id_R \otimes \mathcal{D})(\psi'')}_1
&\le \frac{1}{2}\norm{\psi' - \psi''}_1 \\
&\le \sqrt{\delta} + \frac{\delta}{2}.
\end{aligned}\end{equation}
The expectation of the projection $\psi$ differs by at most this trace distance,
and these two expectations are precisely $F_e(\rho, \mathcal{D} \circ \mathcal{E})$
and $F_e(\rho, \tilde{\mathcal{D}} \circ \tilde{\mathcal{E}})$, proving the
claimed bound.
\qedhere
\end{proof}

\lemGeneralBlindCompression*

\begin{proof}
We handle the uncompressed regime $k \ge d$ from a universal upper bound on
$H_s^\zeta(\rho)$ and invoke Datta and Leditzky~\cite{datta2014second} for
$1 \le k < d$. First, for any $\zeta \in (0, 1)$, retaining only the positive
spectral part of $\rho - (\zeta/d) I_A$ gives
\begin{equation}
\tr\!\left[\left(\rho - \frac{\zeta}{d} I_A\right)\left\{\rho > \frac{\zeta}{d} I_A\right\}\right]
\ge \tr\!\left[\rho - \frac{\zeta}{d} I_A\right] = 1 - \zeta.
\end{equation}
Thus $\gamma = \log_2(\zeta/d)$ is feasible in the definition of
$D_s^\zeta(\rho \| I_A)$, which implies
$H_s^\zeta(\rho) = -D_s^\zeta(\rho \| I_A) \le \log_2 d - \log_2 \zeta$. For
any $\zeta \in (\varepsilon, 1)$, it follows that
\begin{equation}
(\zeta - \varepsilon) 2^{H_s^\zeta(\rho)}
\le \frac{\zeta - \varepsilon}{\zeta}\, d < d,
\end{equation}
so \eqref{eq:finite-dim-converse} holds automatically whenever $k \ge d$.

Assume now that $1 \le k < d$. Then $(\mathcal{E}_C, \mathcal{D}_C, k)$ is an
$\varepsilon$-admissible blind compression code for $\rho$. Applying Datta and
Leditzky~\cite{datta2014second} (Definition 5.4 and Theorem 5.5(ii)) with
smoothing parameter $\eta = \zeta - \varepsilon \in (0, 1 - \varepsilon)$ gives
$\log_2 k \ge H_s^\zeta(\rho) + \log_2(\zeta - \varepsilon)$, and
exponentiating yields \eqref{eq:finite-dim-converse}.

Finally, for $\rho = \omega = I_A/d$ and any $\zeta \in (0, 1)$, every
eigenvalue of $\omega$ equals $1/d$, so $\{\omega > 2^\gamma I_A\}$ equals $I_A$
when $\gamma < -\log_2 d$ and $0$ otherwise (infeasible since $1 - \zeta > 0$).
For $\gamma < -\log_2 d$, $\tr[\omega - 2^\gamma I_A] = 1 - d 2^\gamma \ge 1 - \zeta$
if and only if $\gamma \le \log_2(\zeta/d)$ (which satisfies
$\log_2(\zeta/d) < -\log_2 d$ because $\zeta < 1$). Thus
$D_s^\zeta(\omega \| I_A) = \log_2(\zeta/d)$ and
$H_s^\zeta(\omega) = \log_2 d - \log_2 \zeta$. Substituting into
\eqref{eq:finite-dim-converse} gives $k \ge d(\zeta - \varepsilon)/\zeta$ for
all $\zeta \in (\varepsilon, 1)$, and letting $\zeta \to 1^-$ yields
$k \ge (1 - \varepsilon) d$. \qedhere
\end{proof}

\thmCompressionEnergy*

\begin{proof}
We first prove $E_\rho \ge B_\rho$ by truncating the output to the $q$-photon
subspace, bounding the tail weight via Markov's inequality, and applying
Lemmas~\ref{lem:truncated-compression} and~\ref{lem:general-blind-compression}.
If $E_\rho = \infty$, then $E_\rho \ge B_\rho$ is immediate. Otherwise, fix
$q \in \ZZ_{\ge 0}$ and $\zeta \in (\varepsilon, 1)$, and let $\Pi_q$ be the
$q$-photon Fock-cutoff projector of rank $k_q \coloneqq \binom{q+m}{m} \ge 1$.
In the Fock basis, $\hat{N} \ge (q+1)(I_B - \Pi_q)$, so the Fock-basis
definition of $E_\rho$ yields Markov's inequality
\begin{equation}
\delta \coloneqq \tr[(I_B - \Pi_q)\mathcal{E}(\rho)] \le \frac{E_\rho}{q+1}.
\end{equation}
Applying Lemma~\ref{lem:truncated-compression} with $P = \Pi_q$ and
$\tau = \ket{0^m}\bra{0^m}$ (which lies in $\im(\Pi_q)$ for every $q \ge 0$)
gives a $k_q$-dimensional scheme $(\tilde{\mathcal{E}}, \tilde{\mathcal{D}})$
satisfying $F_e(\rho, \tilde{\mathcal{D}} \circ \tilde{\mathcal{E}}) \ge 1 - \varepsilon_q$,
where $\varepsilon_q \coloneqq \varepsilon + \sqrt{\delta} + \delta/2 \ge \varepsilon > 0$.
If $\varepsilon_q < \zeta$, then $0 < \varepsilon_q < \zeta < 1$, so
Lemma~\ref{lem:general-blind-compression} with error parameter $\varepsilon_q$
gives $k_q 2^{-H_s^\zeta(\rho)} \ge \zeta - \varepsilon_q$. If
$\varepsilon_q \ge \zeta$, the same inequality holds trivially because
$\zeta - \varepsilon_q \le 0$. In either case, since $0 \le \delta \le 1$,
\begin{equation}\begin{aligned}
\left[\zeta - \varepsilon - k_q 2^{-H_s^\zeta(\rho)}\right]_+
&\le \sqrt{\delta} + \frac{\delta}{2} \\
&\le 2\sqrt{\delta} \le 2\sqrt{\frac{E_\rho}{q+1}}.
\end{aligned}\end{equation}
Squaring, rearranging, and taking the supremum over $q \in \ZZ_{\ge 0}$ and
$\zeta \in (\varepsilon, 1)$ proves $E_\rho \ge B_\rho$.

For the explicit bound, we lower-bound $B_\rho$ directly from
\eqref{eq:compression-energy-sup} (independently of whether $E_\rho$ is finite).
Fix $\zeta \in (\varepsilon, 1)$, write $a_\zeta \coloneqq \zeta - \varepsilon$
and $d_\zeta \coloneqq 2^{H_s^\zeta(\rho)}$, and set
$u_\zeta \coloneqq (a_\zeta m! d_\zeta / 2)^{1/m}$. If $u_\zeta < m$, the
positive part vanishes and $B_\rho \ge 0$ is trivial. Otherwise, choose
$q \coloneqq \floor{u_\zeta} - m \in \ZZ_{\ge 0}$ in
\eqref{eq:compression-energy-sup}. Then
\begin{equation}
\binom{q+m}{m} \le \frac{(q+m)^m}{m!} \le \frac{u_\zeta^m}{m!} = \frac{a_\zeta d_\zeta}{2},
\end{equation}
so the bracketed term is at least $a_\zeta/2$, yielding
\begin{equation}
E_\rho \ge B_\rho \ge \frac{a_\zeta^2}{16}(q+1) \ge \frac{a_\zeta^2}{16}(u_\zeta - m).
\end{equation}
Combining the two cases establishes the explicit bound for $B_\rho$ and hence
for $E_\rho$. \qedhere
\end{proof}

\corUniformSourceEnergy*

\begin{proof}
By Lemma~\ref{lem:general-blind-compression},
$2^{-H_s^\zeta(\omega)} = \zeta/d$ for every $\zeta \in (0, 1)$. Substituting
this into \eqref{eq:compression-energy-sup} and writing
$c_q \coloneqq \binom{q+m}{m}/d$ gives, for each fixed $q \in \ZZ_{\ge 0}$,
\begin{equation}
\sup_{\zeta \in (\varepsilon, 1)}
\left[\zeta(1 - c_q) - \varepsilon\right]_+^2
= \left[1 - \varepsilon - c_q\right]_+^2,
\end{equation}
because $\zeta \mapsto \zeta(1 - c_q) - \varepsilon$ is strictly increasing on
$(\varepsilon, 1]$ when $c_q < 1$ (so its squared positive part is nondecreasing
and continuous, approaching $[1 - \varepsilon - c_q]_+^2$ as $\zeta \to 1^-$)
and at most $-\varepsilon < 0$ on $(\varepsilon, 1]$ when $c_q \ge 1$ (so both
sides vanish). Taking the supremum over $q \in \ZZ_{\ge 0}$ and multiplying by
$(q+1)/4$ establishes the equality for $B_\omega$ and $E_\omega \ge B_\omega$.

For the second inequality, the algebraic lower bound on $B_\rho$ from the proof
of Theorem~\ref{thm:compression-energy} with $2^{H_s^\zeta(\omega)} = d/\zeta$
yields
$B_\omega \ge \frac{(\zeta - \varepsilon)^2}{16}\bigl[\bigl(\frac{(\zeta - \varepsilon) m!\, d}{2\zeta}\bigr)^{1/m} - m\bigr]_+$
for every $\zeta \in (\varepsilon, 1)$. Letting $\zeta \to 1^-$ by continuity
on $(\varepsilon, 1]$ gives the second inequality. \qedhere
\end{proof}

\corEnergyScalingRegimes*

\begin{proof}
For part~(1), suppose $n/m \to \ell \in [1, \infty)$ as $m \to \infty$. We
sandwich the maximizing cutoff $q$ around $m x_\ell$, where $\binom{q+m}{m}$
crosses $2^n$. For fixed $x > 0$ and $q = \floor{m x}$, Stirling's approximation
gives
\begin{equation}
\log_2 \binom{q+m}{m} = m g(x) + O(\log m).
\end{equation}
For every fixed $0<x<x_\ell$, we have $g(x)<\ell$, and therefore
\begin{equation}
\frac{\binom{q+m}{m}}{2^n}
= 2^{m(g(x)-\frac{n}{m})+O(\log m)} \to 0.
\end{equation}
Evaluating the objective in $B_{n,m}$ at $q=\floor{m x}$ yields
$\liminf_{m\to\infty} B_{n,m}/m \ge a^2 x/4$. Letting $x$ increase to
$x_\ell$ gives
\begin{equation}
\liminf_{m\to\infty} \frac{B_{n,m}}{m} \ge a^2 \frac{x_\ell}{4}.
\end{equation}
Conversely, for any fixed $x>x_\ell$, we have $g(x)>\ell$, so
$\binom{\floor{m x}+m}{m}/2^n \to \infty$. For all sufficiently large $m$,
monotonicity of $\binom{q+m}{m}$ in $q$ implies that every cutoff
$q \ge \floor{m x}$ gives $[a - \binom{q+m}{m}/2^n]_+ = 0$. Since the
bracketed factor is always at most $a$, any contributing cutoff satisfies
$q + 1 \le \floor{m x} \le m x$ (and $B_{n,m} = 0$ if none contributes), which
gives
\begin{equation}
\limsup_{m\to\infty} \frac{B_{n,m}}{m} \le a^2 \frac{x}{4}.
\end{equation}
Letting $x$ decrease to $x_\ell$ proves $B_{n,m} = (a^2/4 + o(1)) m x_\ell$, and
substituting $m = (1/\ell + o(1)) n$ yields the second equality.

For the large-$\ell$ expansion of $x_\ell$, expanding $g(x)$ as
$x\to\infty$ gives
\begin{equation}
g(x) = \log_2(e x) + \frac{1}{2 x \ln 2} + O(x^{-2}).
\end{equation}
Setting $g(x_\ell) = \ell$ gives $x_\ell \to \infty$ as $\ell \to \infty$ and,
upon exponentiating, $e x_\ell = 2^\ell \exp[-1/(2 x_\ell) + O(x_\ell^{-2})]$,
whence $x_\ell = 2^\ell/e + O(1)$ and substituting back yields
$x_\ell = 2^\ell/e - 1/2 + O(2^{-\ell})$, proving part~(1).

Next, for $m=1$, we have $\binom{q+1}{1}=q+1$. Writing $u=q+1$ gives
\begin{equation}
B_{n,1} = \frac{1}{4} \sup_{u \in \ZZ_{\ge 1}} u\left[a-\frac{u}{2^n}\right]_+^2.
\end{equation}
Any $u > a 2^n$ contributes $0$. On $[0, a 2^n]$, the continuous function
$f(u) = u(a - u/2^n)^2/4$ attains its maximum $(a^3/27) 2^n$ at
$u_* = a 2^n/3$, so $B_{n,1} \le (a^3/27) 2^n$. For $n$ large enough that
$u_* \ge 1$, setting $u = \floor{u_*} = u_* - \theta \in \ZZ_{\ge 1}$
($\theta \in [0, 1)$) gives the exact Taylor identity
$f(u_*) - f(u) = a\theta^2/(4 \cdot 2^n) + \theta^3/(4 \cdot 4^n) = O(2^{-n})$,
yielding $B_{n,1} = (a^3/27 + o(1)) 2^n$ and proving part~(2).

Finally, for part~(3), let $n, m \ge 1$ be integers satisfying
$n/m \ge \log_2(4 e / a)$. By the second inequality of
Corollary~\ref{cor:uniform-source-energy} with $d = 2^n$, together with
$m! \ge (m/e)^m$ and $(a/2)^{1/m} \ge a/2$ (as $0 < a/2 < 1$),
\begin{equation}
\left(\frac{a m! 2^n}{2}\right)^{\frac{1}{m}}
\ge \frac{a}{2} \frac{m}{e} 2^{n/m}
= \frac{a}{2 e} m 2^{n/m}.
\end{equation}
Because $2^{n/m} \ge 4 e / a$, we have $(a/(2 e)) m 2^{n/m} \ge 2 m$, so
subtracting $m$ leaves at least $(a/(4 e)) m 2^{n/m}$, and hence
\begin{equation}
B_{n,m} \ge \frac{a^2}{16} \frac{a}{4 e} m 2^{n/m} = \frac{a^3}{64 e} m 2^{n/m}.
\end{equation}
For the upper bound, note that for every $q \in \ZZ_{\ge 0}$ and $m \ge 1$,
$\binom{q+m}{m} = \prod_{j=1}^m (q+j)/j \ge ((q+m)/m)^m$. Any $q$ yielding
a positive bracket in $B_{n,m}$ must satisfy $\binom{q+m}{m} < a 2^n < 2^n$,
whence $q + 1 \le q + m < m 2^{n/m}$. Since $[a - \binom{q+m}{m}/2^n]_+ \le a$,
every term in the supremum is at most $(a^2/4) m 2^{n/m}$, proving part~(3).
\qedhere
\end{proof}

\propSharpUniformEnergy*

\begin{proof}
For part~(1), we express $F_e(\omega, \mathcal{D} \circ \mathcal{E})$ as a
squared Hilbert--Schmidt norm, split the identity on $B$ into rank-$1$ basis
projections inside $\im(P)$ plus the tail $I_B - P$, and sum the resulting
photon-cutoff tails via the layer-cake identity. Let
$\ket{\Omega} = d^{-1/2}\sum_{x=0}^{d-1}\ket{x}_R \otimes \ket{x}_A$ be the
maximally entangled purification of $\omega = I_A/d$ on $R \otimes A$, and
write $\Omega \coloneqq \ket{\Omega}\bra{\Omega}$. Define the bipartite output
state $\sigma_{RB} \coloneqq (\id_R \otimes \mathcal{E})(\Omega) \in \mathcal{T}(R \otimes B)$
(with marginals $\tr_B \sigma_{RB} = I_R/d$ and $\tr_R \sigma_{RB} = \mathcal{E}(\omega)$)
and the bounded operator
$Q_{RB} \coloneqq (\id_R \otimes \mathcal{D}^*)(\Omega) \in \mathcal{B}(R \otimes B)$,
where $\mathcal{D}^*: \mathcal{B}(A) \to \mathcal{B}(B)$ is the unital
completely positive Banach adjoint of $\mathcal{D}$. Because
$0 \le \Omega \le I_{RA}$, we have $0 \le Q_{RB} \le I_{RB}$. By duality,
$F_e(\omega, \mathcal{D} \circ \mathcal{E}) = \tr(\sigma_{RB} Q_{RB}) = \norm{\sigma_{RB}^{1/2} Q_{RB}^{1/2}}_2^2$,
where $\norm{\cdot}_2$ denotes the Hilbert--Schmidt norm.

Fix an orthonormal basis $\{\ket{e_j}\}_{j=1}^k$ of $\im(P)$ (empty if $k = 0$),
and set $P_j \coloneqq \ket{e_j}\bra{e_j}$ and $P^\perp \coloneqq I_B - P$, so
that $\sum_{j=1}^k (I_R \otimes P_j) + I_R \otimes P^\perp = I_{RB}$. Because
$\sigma_{RB}^{1/2}$ is Hilbert--Schmidt and $Q_{RB}^{1/2}$ is bounded, the
triangle inequality gives
\begin{equation}\begin{aligned}
\sqrt{F_e(\omega, \mathcal{D} \circ \mathcal{E})}
&\le \sum_{j=1}^k \norm{\sigma_{RB}^{1/2} (I_R \otimes P_j) Q_{RB}^{1/2}}_2 \\
&\quad + \norm{\sigma_{RB}^{1/2} (I_R \otimes P^\perp) Q_{RB}^{1/2}}_2.
\end{aligned}\end{equation}
For the tail term, $0 \le Q_{RB} \le I_{RB}$ gives
\begin{equation}\begin{aligned}
\norm{\sigma_{RB}^{1/2} (I_R \otimes P^\perp) Q_{RB}^{1/2}}_2^2
&= \tr[(I_R \otimes P^\perp)\sigma_{RB}(I_R \otimes P^\perp) Q_{RB}] \\
&\le \tr[(I_R \otimes P^\perp)\sigma_{RB}]
= \tr[P^\perp \mathcal{E}(\omega)] = \delta.
\end{aligned}\end{equation}
For each $1 \le j \le k$, set
$A_j \coloneqq (I_R \otimes \bra{e_j})\sigma_{RB}(I_R \otimes \ket{e_j}) \ge 0$
and $B_j \coloneqq (I_R \otimes \bra{e_j}) Q_{RB} (I_R \otimes \ket{e_j}) \ge 0$
on $\mathcal{H}_R$. Because $P_j$ has rank $1$,
$(I_R \otimes P_j)\sigma_{RB}(I_R \otimes P_j) = A_j \otimes P_j$ and
$(I_R \otimes P_j) Q_{RB} (I_R \otimes P_j) = B_j \otimes P_j$, so $P_j^2 = P_j$,
trace cyclicity, and $\tr_B(P_j) = 1$ give
$\norm{\sigma_{RB}^{1/2}(I_R \otimes P_j) Q_{RB}^{1/2}}_2^2 = \tr[(A_j \otimes P_j)(B_j \otimes P_j)] = \tr_R(A_j B_j)$.
Since $P_j \le I_B$, every $\ket{u} \in \mathcal{H}_R$ satisfies
$\bra{u} A_j \ket{u} = \tr[\sigma_{RB}(\ket{u}\bra{u} \otimes P_j)] \le \bra{u}(\tr_B \sigma_{RB})\ket{u} = \norm{\ket{u}}^2/d$,
so $A_j \le I_R/d$. By unitality $\mathcal{D}^*(I_A) = I_B$,
$\tr_R(B_j) = d^{-1}\sum_{x=0}^{d-1}\bra{e_j}\mathcal{D}^*(\ket{x}\bra{x})\ket{e_j} = d^{-1}\bra{e_j} I_B \ket{e_j} = d^{-1}$.
Hence $\tr_R(A_j B_j) \le d^{-1}\tr_R(B_j) = d^{-2}$, so each basis term is at
most $1/d$, establishing \eqref{eq:hs-subspace-tail}. Applying
\eqref{eq:hs-subspace-tail} to each Fock cutoff projector $\Pi_q$ (of rank
$\binom{q+m}{m}$) yields
$\delta_q \coloneqq \tr[(I_B - \Pi_q)\mathcal{E}(\omega)] \ge [\sqrt{a} - \binom{q+m}{m}/2^n]_+^2$.
Using the operator identity $\hat{N} = \sum_{q=0}^\infty (I_B - \Pi_q)$ on Fock
states and Tonelli's theorem for nonnegative sums gives
$E_\omega = \sum_{q=0}^\infty \delta_q \ge B_{n,m}^{\mathrm{sharp}}$, proving
part~(1).

For part~(2), we first construct a vacuum-initialized unitary channel achieving
$E_\omega = a\, E_{\mathrm{pack}}(n, m)$ with $F_e > a$, and then sandwich
$B_{n,m}^{\mathrm{sharp}}/m$ and $a\, E_{\mathrm{pack}}(n, m)/m$ around
$a x_\ell$ as $m \to \infty$. Let $\{\ket{\mathbf{n}_x}\}_{x=0}^{d-1}$ be
$d = 2^n$ distinct $m$-mode Fock states of minimum total photon number
$\abs{\mathbf{n}_x}_1 \coloneqq \sum_{j=1}^m (\mathbf{n}_x)_j$ with
$\mathbf{n}_0 = 0^m$, so that
$E_{\mathrm{pack}}(n, m) = d^{-1} \sum_{x=0}^{d-1} \abs{\mathbf{n}_x}_1$.
Define a linear map $W_0: \mathcal{H}_A \to \mathcal{H}_A \otimes \mathcal{H}_B$
on the computational basis by
\begin{equation}\begin{aligned}
W_0 \ket{0}_A &\coloneqq \ket{0}_A \otimes \ket{0^m}_B, \\
W_0 \ket{x}_A &\coloneqq \sqrt{a}\,\ket{0}_A \otimes \ket{\mathbf{n}_x}_B
  + \sqrt{\varepsilon}\,\ket{x}_A \otimes \ket{0^m}_B
\end{aligned}\end{equation}
for $1 \le x \le d - 1$. The vectors $\{W_0\ket{x}_A\}_{x=0}^{d-1}$ are
orthonormal, because $\ket{0}_A \otimes \ket{\mathbf{n}_x}_B$ are mutually
orthogonal across $0 \le x \le d - 1$ and $\ket{x}_A \otimes \ket{0^m}_B$
($1 \le x \le d - 1$) are mutually orthogonal and orthogonal to the
$\ket{0}_A$ sector. Since both $\mathcal{H}_A \otimes \ket{0^m}_B$ and
$\im(W_0)$ have separable infinite-dimensional orthogonal complements in
$\mathcal{H}_A \otimes \mathcal{H}_B$, $W_0$ extends to a unitary $V$ on
$A \otimes B$ satisfying $V(\ket{x}_A \otimes \ket{0^m}_B) = W_0\ket{x}_A$.
Because $\ket{0}_A \perp \ket{x}_A$ for $x \ge 1$, tracing out $A$ eliminates
cross terms in
$\mathcal{E}(X) = \tr_A[V(X \otimes \ket{0^m}\bra{0^m})V^\dagger]$, so the
encoded mean photon number is
$E_\omega = d^{-1}\sum_{x=1}^{d-1} a \abs{\mathbf{n}_x}_1 = a\, E_{\mathrm{pack}}(n, m)$
(as $\abs{\mathbf{n}_0}_1 = 0$). Pairing $\mathcal{E}$ with the CPTP decoder
$\mathcal{D}(Y) \coloneqq K_0 Y K_0^\dagger + \tr[(I_B - K_0^\dagger K_0)Y]\,\omega$,
where $K_0 \coloneqq \sum_{x=0}^{d-1}\ket{x}_A\bra{\mathbf{n}_x}_B$, and
retaining only the $\ket{0}_A$-trace Kraus operator
$M_0 \coloneqq \ket{\mathbf{n}_0}\bra{0} + \sqrt{a}\sum_{x=1}^{d-1}\ket{\mathbf{n}_x}\bra{x}$
of $\mathcal{E}$ (evaluating \eqref{eq:entanglement-fidelity} on $\ket{\Omega}$)
gives
\begin{equation}
F_e(\omega, \mathcal{D} \circ \mathcal{E})
\ge \abs*{\frac{1}{d}\tr(K_0 M_0)}^2
= \left(\frac{1 + (d - 1)\sqrt{a}}{d}\right)^2 > a,
\end{equation}
where the strict inequality holds because $\sqrt{a} < 1$.

Now fix $\ell \in [1, \infty)$ with $g(x_\ell) = \ell$ and let $m \to \infty$
with $n/m \to \ell$. For any $\eta \in (0, x_\ell)$, set
$q_m^- \coloneqq \floor{(x_\ell - \eta) m}$. As in the proof of
Corollary~\ref{cor:energy-scaling-regimes},
$m^{-1}\log_2\binom{q_m^- + m}{m} \to g(x_\ell - \eta) < \ell$, so
$\binom{q+m}{m}/2^n \le \binom{q_m^- + m}{m}/2^n \to 0$ uniformly over
$0 \le q \le q_m^-$. Retaining the first $q_m^- + 1$ summands of
$B_{n,m}^{\mathrm{sharp}}$ gives
$\liminf_{m\to\infty} B_{n,m}^{\mathrm{sharp}}/m \ge a(x_\ell - \eta)$.
Conversely, for $q_m^+ \coloneqq \floor{(x_\ell + \eta) m}$,
$m^{-1}\log_2\binom{q_m^+ + m}{m} \to g(x_\ell + \eta) > \ell$, so
$\binom{q_m^+ + m}{m} \ge 2^n$ for all sufficiently large $m$. All $2^n$
lowest-energy Fock states then lie inside $\im(\Pi_{q_m^+})$, giving
$E_{\mathrm{pack}}(n, m) \le q_m^+ \le (x_\ell + \eta) m$ and hence
$\limsup_{m\to\infty} E_{\min}(n, m, \varepsilon)/m \le \limsup_{m\to\infty} a\, E_{\mathrm{pack}}(n, m)/m \le a(x_\ell + \eta)$.
Letting $\eta \to 0^+$ alongside
$B_{n,m}^{\mathrm{sharp}} \le E_{\min}(n, m, \varepsilon)$ establishes
\eqref{eq:exact-multimode-constant} and proves part~(2).
\qedhere
\end{proof}

\subsection{Proofs of the hybrid-ISA complexity bounds}\label{app:proofs-isa}

\lemIsaEnergyGrowth*

\begin{proof}
We bound single-gate photon growth on a finite-energy purification and induct
over the $L$ gates of $V$ (suppressing $I_A$ and $I_{R'}$ where clear):
commuting gates preserve $E$, displacements shift $\sqrt{E}$ additively, and
sideband gates conserve $\hat{N} + Q$. For a single gate $U$ acting on a state
$\rho$ with $E = \tr[\rho \hat{N}] < \infty$, let $\rho' = U \rho U^\dagger$,
$E' = \tr[\rho' \hat{N}]$, and let
$\ket{\psi} \in \mathcal{Q} = \dom(\hat{N}^{1/2})$ (inside
$\mathcal{H}_A \otimes \mathcal{H}_B \otimes \mathcal{H}_{R'}$) be a normalized
purification of $\rho$, so $E = \sum_{j=1}^m \norm{a_j \ket{\psi}}^2$.
Single-qubit rotations, number-selective qubit rotations $\mathrm{SQR}$, and
passive beam splitters ($U^\dagger a_j U = \sum_{j'} W_{j j'} a_{j'}$ with $W$
unitary) all commute with $\hat{N}$ and thus preserve $\mathcal{Q}$ and $E$.

For $U = \mathrm{CD}(\beta)$ or $U = D(\alpha)$ on mode $j_0$, the Weyl
displacement identity (preserving $\mathcal{Q}$ by closedness of $a_j$ from
finite Fock states) gives $U^\dagger a_j U = a_j + \delta_{j j_0} C$, where
$C = \beta Z_r$ or $C = \alpha I$ obeys $\norm{C}_{\mathrm{op}} = \abs{\beta}$
or $\abs{\alpha}$. By the triangle inequality,
$\norm{a_{j_0} U \ket{\psi}} = \norm{(a_{j_0} + C) \ket{\psi}} \le \norm{a_{j_0} \ket{\psi}} + \norm{C}_{\mathrm{op}}$,
while $\norm{a_j U \ket{\psi}} = \norm{a_j \ket{\psi}}$ for $j \ne j_0$.
Squaring and using $\norm{a_{j_0} \ket{\psi}} \le \sqrt{E}$ yields
\begin{equation}\begin{aligned}
E' &= \norm{a_{j_0} U \ket{\psi}}^2 + \sum_{j \ne j_0} \norm{a_j \ket{\psi}}^2 \\
&\le E + 2\norm{a_{j_0} \ket{\psi}}\norm{C}_{\mathrm{op}} + \norm{C}_{\mathrm{op}}^2
\le \bigl(\sqrt{E} + \norm{C}_{\mathrm{op}}\bigr)^2,
\end{aligned}\end{equation}
so $\sqrt{E'} \le \sqrt{E} + \norm{C}_{\mathrm{op}}$. Inducting over the $L$
gates of $V$ (trivial at $L = 0$) proves part~(1).

For a red-sideband gate $U = \mathrm{JC}(\theta, \varphi)$ on mode $j_0$ and
an addressed qubit with excited-state projector $Q = \ket{e}\bra{e}$ (and
similarly for blue-sideband gates with $Q = \ket{g}\bra{g}$), the generator
commutes with $\hat{N} + Q$, so $U$ commutes strongly with $\hat{N} + Q$,
preserves $\mathcal{Q} = \dom((\hat{N}+Q)^{1/2})$, and satisfies
$U^\dagger \hat{N} U = \hat{N} + Q - U^\dagger Q U \le \hat{N} + I$ as
quadratic forms on $\mathcal{Q}$ (since $0 \le Q \le I$). Taking expectations
gives $E' \le E + 1$, so $E_L \le E_0 + J_L$. Moreover, for each
$q \in \ZZ_{\ge 0}$, in the joint eigenbasis of the commuting self-adjoint
operators $\hat{N}$ and $Q$ ($0 \le Q \le I$), the spectral subspaces satisfy
$\im(\Pi_q) = \{\hat{N} \le q\} \subseteq \{\hat{N} + Q \le q + 1\} \subseteq \{\hat{N} \le q + 1\} = \im(\Pi_{q+1})$.
Since $U$ preserves $\{\hat{N} + Q \le q + 1\}$, it obeys
$U(\im(\Pi_q)) \subseteq \im(\Pi_{q+1})$, i.e., $U \Pi_q = \Pi_{q+1} U \Pi_q$.
Single-qubit rotations and passive beam splitters commute with $\Pi_q$. If
$\tr_A(\rho_0) = \ket{0^m}\bra{0^m}$, positivity of $\rho_0$ and
$\tr[(I_A \otimes (I_B - \Pi_0))\rho_0] = 0$ give
$(I_A \otimes \Pi_0)\rho_0(I_A \otimes \Pi_0) = \rho_0$, and induction over the
$L$ gates yields $(I_A \otimes \Pi_{J_L})\rho_L(I_A \otimes \Pi_{J_L}) = \rho_L$,
proving part~(2). \qedhere
\end{proof}

\thmIsaTransferComplexity*

\begin{proof}
On the input $\rho_0 = \rho \otimes \sigma_{0,B}$, the final reduced
mode state is $\mathcal{E}(\rho)$ with mean photon number
$E_L = E_\rho \ge B_\rho$ by Theorem~\ref{thm:compression-energy}. Part~(1)
follows immediately from $\sqrt{E_L} \le \sqrt{E_0} + b_L$ in
part~(1) of Lemma~\ref{lem:isa-energy-growth}, and the first bound in part~(2) follows
from $E_L \le E_0 + J_L$ in part~(2) of Lemma~\ref{lem:isa-energy-growth}. When
$\sigma_{0,B} = \ket{0^m}\bra{0^m}$, part~(2) of Lemma~\ref{lem:isa-energy-growth} further
shows that $\mathcal{E}(\rho)$ is supported entirely inside the subspace
$\mathcal{H}_C = \im(\Pi_{J_L})$ of dimension $k = \binom{J_L + m}{m}$. Thus the
truncation error in Lemma~\ref{lem:truncated-compression} is $\delta = 0$, so
Lemma~\ref{lem:general-blind-compression} directly gives the stated binomial
lower bounds. \qedhere
\end{proof}

\propPhaseSpaceModeFactor*

\begin{proof}
We first factor $M(\rho_B) = T^\dagger T$ via a purification map $T$ so that
$\tr\sqrt{M(\rho_B)} = \norm{T}_1$ is unitarily invariant under rotations and
beam splitters and subadditive under conditional displacements. For a joint
state $\rho_{AB}$ on $A \otimes B$ with a normalized purification
$\ket{\psi} \in \mathcal{H}_A \otimes \mathcal{H}_B \otimes \mathcal{H}_{R'}$
in $\mathcal{Q}$, define
$T \coloneqq \sum_{j=1}^m a_j \ket{\psi}\bra{j}: \CC^m \to \mathcal{H}_A \otimes \mathcal{H}_B \otimes \mathcal{H}_{R'}$,
where $\{\ket{j}\}_{j=1}^m$ is the standard basis of $\CC^m$. Since $\ket{\psi}$
purifies $\rho_B$, its Gram matrix satisfies
$(T^\dagger T)_{j' j} = \langle a_{j'}\psi, a_j\psi\rangle = \tr[(a_{j'}\rho_B^{1/2})^\dagger (a_j\rho_B^{1/2})] = M(\rho_B)_{j' j}$,
so $T^\dagger T = M(\rho_B)$ and $\tr\sqrt{M(\rho_B)} = \norm{T}_1$ depend only on
$\rho_B$. Applying a gate $U$ on $A \otimes B$ evolves $\ket{\psi}$ to
$U \ket{\psi}$ (suppressing $I_{R'}$), sending $T$ to
$T' = \sum_{j=1}^m a_j U \ket{\psi}\bra{j} = U \sum_{j=1}^m (U^\dagger a_j U) \ket{\psi}\bra{j}$.
This equals $U T$ for a single-qubit rotation (commuting with each $a_j$), and
by the transformation rules in Lemma~\ref{lem:isa-energy-growth} (which
preserve $\mathcal{Q}$), it equals $U T W^\top$ for a passive beam splitter and
$U (T + \beta Z_r \ket{\psi}\bra{j_0})$ for $\mathrm{CD}(\beta)$ on mode $j_0$.
Because the trace norm is unitarily invariant and
$\norm{\beta Z_r \ket{\psi}\bra{j_0}}_1 = \abs{\beta}$, induction via the
triangle inequality gives
$\tr\sqrt{M(\mathcal{E}(\omega))} \le \tr\sqrt{M(\sigma_{0,B})} + b_L$. Since
$\tr M(\sigma_{0,B}) = E_0$, Cauchy--Schwarz on the $m$ eigenvalues of
$M(\sigma_{0,B})$ gives $\tr\sqrt{M(\sigma_{0,B})} \le \sqrt{m E_0}$, proving the
first bound.

For the second bound, we rotate to the eigenbasis of $M(\mathcal{E}(\omega))$,
truncate to a weighted Fock simplex via Markov's inequality, count lattice
points by volume packing, and apply AM--GM. Let $\lambda_1, \dots, \lambda_m$
be the eigenvalues of $M(\mathcal{E}(\omega))$, finite by
Lemma~\ref{lem:isa-energy-growth}, with diagonalizing unitary
$V_0 \in \CC^{m \times m}$ ($V_0^\dagger M V_0 = \mathrm{diag}(\lambda_1, \dots, \lambda_m)$),
and pass via the passive Gaussian mode unitary $U$ satisfying
$a_j' \coloneqq U^\dagger a_j U = \sum_k (V_0^\top)_{j k} a_k = \sum_k (V_0)_{k j} a_k$
to rotated modes with number operators $\hat{n}_j' = (a_j')^\dagger a_j'$ obeying
$\tr[\mathcal{E}(\omega) \hat{n}_j'] = (V_0^\dagger M V_0)_{j j} = \lambda_j$. Let $P$
project onto the span of their Fock states $\ket{n_1, \dots, n_m}$ with
$\sum_j n_j/(1+\lambda_j) \le 16 m/a^2$, and let $k = \rank(P)$. Since
$1 + \lambda_j \ge 1 > 0$, the positive operator
$\hat{G} \coloneqq \sum_j \hat{n}_j'/(1 + \lambda_j)$ is well-defined even
when some $\lambda_j = 0$ and obeys
$\hat{G}(I_B - P) \ge (16 m/a^2)(I_B - P)$, so Markov's inequality gives
\begin{equation}
\delta \coloneqq \tr[(I_B-P)\mathcal{E}(\omega)]
\le \frac{a^2}{16 m} \sum_j \frac{\lambda_j}{1+\lambda_j} \le \frac{a^2}{16},
\end{equation}
so $\sqrt{\delta} + \delta/2 \le 2\sqrt{\delta} \le a/2$. Hence
Lemma~\ref{lem:truncated-compression} and Lemma~\ref{lem:general-blind-compression},
with error parameter $\varepsilon + a/2 < 1$, give $k \ge (a/2) 2^n$. The unit cubes
$(n_1, \dots, n_m) + [0,1)^m$ are disjoint and lie in the simplex
$\{x \in \RR_{\ge 0}^m : \sum_j x_j/(1+\lambda_j) \le 16 m/a^2 + m\}$ (since
$1/(1+\lambda_j) \le 1$), whose volume
is $(m + 16 m/a^2)^m \prod_j (1+\lambda_j)/m!$. With $m! \ge (m/e)^m$ and
$1 + 16/a^2 \le 17/a^2$, this gives
\begin{equation}
\frac{a}{2} 2^n \le k \le \left(\frac{17 e}{a^2}\right)^m \prod_j (1+\lambda_j).
\end{equation}
Finally, $\sqrt{1+\lambda_j} \le 1 + \sqrt{\lambda_j}$ and the AM--GM inequality give
\begin{equation}\begin{aligned}
\tr\sqrt{M(\mathcal{E}(\omega))} = \sum_j \sqrt{\lambda_j}
&\ge m \left[\prod_j (1+\lambda_j)^{1/(2m)} - 1\right] \\
&\ge m \left[\left(\frac{a}{2}\right)^{\frac{1}{2m}} \frac{a}{\sqrt{17 e}} \, 2^{n/(2m)} - 1\right],
\end{aligned}\end{equation}
and $(a/2)^{1/(2m)} \ge (a/2)^{1/2}$ proves the second bound. \qedhere
\end{proof}

\propTwoDQspTightness*

\begin{proof}
We build a single-mode $k$-qubit circuit $V^{(k)}(\Delta) = U_p U_x$ mapping
each $X$-basis state to a centered two-dimensional displacement $D(\alpha_\mu)$
of a fixed near-vacuum state $\tau_0$, decode it via a $K$-level polar decoder
$\mathcal{D}_K$, tensor across $m$ balanced modes for part~(1), and analyze
$\mathcal{D}_{\mathrm{inv}}$ via its $\ket{0^n}_Z$ Kraus branch for part~(2).

\textbf{Single-mode encoder and budget.} Adopt the quadratures
$\hat{x} \coloneqq (a + a^\dagger)/\sqrt{2}$ and
$\hat{p} \coloneqq (a - a^\dagger)/(i\sqrt{2})$ ($[\hat{x}, \hat{p}] = i$),
so $D(\alpha) = \exp(\alpha a^\dagger - \alpha^* a)$ satisfies
$e^{-i c \hat{p}} = D(c/\sqrt{2})$ and $e^{+i c \hat{x}} = D(i c/\sqrt{2})$
for $c \in \RR$. Conjugating $\mathrm{CD}(\beta) = \exp[(\beta a^\dagger - \beta^* a) Z]$
by single-qubit rotations implements $e^{-i c \hat{p} P}$ and $e^{\pm i c \hat{x} P}$
for any Pauli $P \in \{X, Y, Z\}$ at amplitude $\abs{\beta} = \abs{c}/\sqrt{2}$.
On a single mode ($m = 1$) with $k \ge 1$ qubits split into registers of sizes
$k_1 \coloneqq \floor{k/2}$ and $k_2 \coloneqq \ceil{k/2}$ ($d_k \coloneqq 2^k$),
given $\Delta > 0$ set $s_{x,j} \coloneqq 1$ for $1 \le j < k_1$,
$s_{x,k_1} \coloneqq -1$, $c_{x,j} \coloneqq s_{x,j} \Delta 2^{j-2}$, and
$\theta_{x,j} \coloneqq \pi/(2^j \Delta)$ for $1 \le j \le k_1$ (at $k = 1$,
$k_1 = 0$ and the $x$-register is empty, with $U_x = V_x = I$,
$x_{\boldsymbol{\sigma}} = 0$, and $\eta(\boldsymbol{\sigma}) = 1$), and define
$s_{p,j}, c_{p,j}, \theta_{p,j}$ ($1 \le j \le k_2$) analogously with $k_2$ in
place of $k_1$. Set $V^{(k)} = V^{(k)}(\Delta) \coloneqq U_p U_x$, where
$U_x \coloneqq G_{x,1}\cdots G_{x,k_1}$ and
$U_p \coloneqq G_{p,1}\cdots G_{p,k_2}$ with
\begin{equation}\begin{aligned}
G_{x,j} &\coloneqq e^{-i \theta_{x,j} \hat{x} Y_j} e^{-i c_{x,j} \hat{p} X_j}, \\
G_{p,j} &\coloneqq e^{-i \theta_{p,j} \hat{p} Y_j} e^{+i c_{p,j} \hat{x} X_j},
\end{aligned}\end{equation}
acting on the first $k_1$ and last $k_2$ qubits, respectively. Each $G_{x,j}$
shifts $\hat{x}$ conditionally on qubit $j$'s $X$-eigenvalue and uses the
accumulated shift to rotate qubit $j$ back to $\ket{0}_Z$ up to a small
input-independent kick, and $U_p$ repeats along $\hat{p}$. Thus $V^{(k)}$ uses
$2k$ conditional displacements and single-qubit rotations with exact budget
\begin{equation}\begin{aligned}
b_L^{(k)}
&= \frac{1}{\sqrt{2}}\sum_{j=1}^{k_1} (\abs{c_{x,j}} + \theta_{x,j})
  + \frac{1}{\sqrt{2}}\sum_{j=1}^{k_2} (\abs{c_{p,j}} + \theta_{p,j}) \\
&= \frac{\Delta}{2\sqrt{2}}(2^{k_1} + 2^{k_2} - 2)
  + \frac{\pi}{\sqrt{2}\Delta}(2 - 2^{-k_1} - 2^{-k_2}).
\end{aligned}\end{equation}

\textbf{Master identity, reduced channel, and tail bound.} On the $X$-eigenbasis
$\ket{\mu}_X \coloneqq \ket{\boldsymbol{\sigma}}_X \otimes \ket{\boldsymbol{\tau}}_X$
($\boldsymbol{\sigma} \in \{\pm 1\}^{k_1}$, $\boldsymbol{\tau} \in \{\pm 1\}^{k_2}$),
define the lattice coordinates
$x_{\boldsymbol{\sigma}} \coloneqq \sum_{j=1}^{k_1} c_{x,j} \sigma_j$ and
$p_{\boldsymbol{\tau}} \coloneqq \sum_{j=1}^{k_2} c_{p,j} \tau_j$ (a centered
two-dimensional grid of spacing $\Delta$ along both axes) and set
$\alpha_\mu \coloneqq (x_{\boldsymbol{\sigma}} + i p_{\boldsymbol{\tau}})/\sqrt{2}$.
In $U_x(\ket{\boldsymbol{\sigma}}_X \otimes \ket{0}_B)$, commuting every shift
$e^{-i c_{x,r} \sigma_r \hat{p}}$ ($j \le r \le k_1$) to the left of
$e^{-i \theta_{x,j} \hat{x} Y_j}$ via
$e^{+i c \hat{p}} \hat{x} e^{-i c \hat{p}} = \hat{x} + c$ replaces $\hat{x}$
by $\hat{x} + \sum_{r=j}^{k_1} c_{x,r} \sigma_r$. For $j = k_1$,
$\theta_{x,k_1} c_{x,k_1} \sigma_{k_1} = -\frac{\pi}{4}\sigma_{k_1}$ and
$e^{+i\frac{\pi}{4}\sigma_{k_1} Y_{k_1}}\ket{\sigma_{k_1}}_X = \ket{0}_Z$.
For $1 \le j < k_1$, the integer
$\sum_{r=j+1}^{k_1} s_{x,r} 2^{r-1-j}\sigma_r = 2 q_j + 1$ ($q_j \in \ZZ$)
is odd, so
$\theta_{x,j}\sum_{r=j}^{k_1} c_{x,r}\sigma_r = \frac{\pi}{4}\sigma_j + (\frac{\pi}{2} + q_j \pi)$
and
$e^{-i(\frac{\pi}{2}+q_j\pi) Y_j} e^{-i\frac{\pi}{4}\sigma_j Y_j}\ket{\sigma_j}_X = (-1)^{q_j+1}\sigma_j\ket{0}_Z$.
With $\eta(\boldsymbol{\sigma}) \coloneqq \prod_{j=1}^{k_1-1} (-1)^{q_j+1}\sigma_j \in \{\pm 1\}$
and $V_x \coloneqq \prod_{j=1}^{k_1} e^{-i\theta_{x,j}\hat{x} Y_j}$, we get
\begin{equation}
U_x(\ket{\boldsymbol{\sigma}}_X \otimes \ket{0}_B)
= \eta(\boldsymbol{\sigma}) e^{-i x_{\boldsymbol{\sigma}} \hat{p}}
  V_x (\ket{0^{k_1}}_Z \otimes \ket{0}_B).
\end{equation}
Analogously, using $e^{-i c \hat{x}} \hat{p} e^{+i c \hat{x}} = \hat{p} + c$
and $V_p \coloneqq \prod_{j=1}^{k_2} e^{-i\theta_{p,j}\hat{p} Y_j}$ gives
$U_p(\ket{\boldsymbol{\tau}}_X \otimes \ket{\psi}_B) = \eta(\boldsymbol{\tau}) e^{+i p_{\boldsymbol{\tau}} \hat{x}} V_p (\ket{0^{k_2}}_Z \otimes \ket{\psi}_B)$.
Conjugating $U_p$ by $e^{-i x_{\boldsymbol{\sigma}}\hat{p}}$ via
$e^{+i x_{\boldsymbol{\sigma}}\hat{p}}\hat{x} e^{-i x_{\boldsymbol{\sigma}}\hat{p}} = \hat{x} + x_{\boldsymbol{\sigma}}$
sends each $G_{p,j}$ to $G_{p,j} e^{+i c_{p,j} x_{\boldsymbol{\sigma}} X_j}$,
and since $e^{+i c_{p,j} x_{\boldsymbol{\sigma}} X_j}$ acts only on the $j$-th
$p$-qubit it commutes past $G_{p,r}$ for $r > j$, giving
$e^{+i x_{\boldsymbol{\sigma}}\hat{p}} U_p e^{-i x_{\boldsymbol{\sigma}}\hat{p}} = U_p \prod_{j=1}^{k_2} e^{+i c_{p,j} x_{\boldsymbol{\sigma}} X_j}$.
Acting on $\ket{\boldsymbol{\tau}}_X$ extracts the scalar phase
$e^{+i x_{\boldsymbol{\sigma}} p_{\boldsymbol{\tau}}}$, and the Weyl identity
$e^{+i x p} e^{-i x \hat{p}} e^{+i p \hat{x}} = e^{+\frac{i}{2} x p} D((x+ip)/\sqrt{2})$
yields the exact master identity
\begin{equation}\label{eq:2d-qsp-master}
V^{(k)}(\ket{\mu}_X \otimes \ket{0}_B)
= e^{i\phi(\mu)} \bigl(I_A \otimes D(\alpha_\mu)\bigr) V_p V_x (\ket{0^k}_Z \otimes \ket{0}_B),
\end{equation}
with $e^{i\phi(\mu)} \coloneqq \eta(\boldsymbol{\sigma})\eta(\boldsymbol{\tau}) e^{+\frac{i}{2} x_{\boldsymbol{\sigma}} p_{\boldsymbol{\tau}}}$.

Tracing out the $k$ qubits in the $Y$-eigenbasis $\{\ket{\mathbf{r}}_Y \otimes \ket{\mathbf{s}}_Y\}$
($\mathbf{r} \in \{\pm 1\}^{k_1}$, $\mathbf{s} \in \{\pm 1\}^{k_2}$) gives
$\mathcal{E}^{(k)}(\ket{\mu}_X\bra{\nu}_X) = e^{i(\phi(\mu)-\phi(\nu))} D(\alpha_\mu)\tau_0 D(\alpha_\nu)^\dagger$,
where
$\tau_0 \coloneqq 2^{-k}\sum_{\mathbf{r},\mathbf{s}} \ket{\gamma_{\mathbf{r},\mathbf{s}}}\bra{\gamma_{\mathbf{r},\mathbf{s}}}$
is a uniform mixture of coherent states (up to a global phase)
$\ket{\gamma_{\mathbf{r},\mathbf{s}}} \coloneqq e^{-i\Omega_p(\mathbf{s})\hat{p}} e^{-i\Omega_x(\mathbf{r})\hat{x}}\ket{0}_B$
with $\Omega_x(\mathbf{r}) \coloneqq \sum_{j=1}^{k_1} r_j \theta_{x,j}$,
$\Omega_p(\mathbf{s}) \coloneqq \sum_{j=1}^{k_2} s_j \theta_{p,j}$, and
complex amplitude $\gamma_{\mathbf{r},\mathbf{s}} = (\Omega_p(\mathbf{s}) - i \Omega_x(\mathbf{r}))/\sqrt{2}$.
By independent Rademacher signs, $\mathbb{E}_\mu[\alpha_\mu] = 0$ and
$\mathbb{E}_{\mathbf{r},\mathbf{s}}[\gamma_{\mathbf{r},\mathbf{s}}] = 0$, so
the exact mean photon number of $\mathcal{E}^{(k)}(\omega_k)$ is
\begin{equation}\begin{aligned}
E_\omega^{(k)}
&= \mathbb{E}_\mu[\abs{\alpha_\mu}^2] + \mathbb{E}_{\mathbf{r},\mathbf{s}}[\abs{\gamma_{\mathbf{r},\mathbf{s}}}^2] \\
&= \frac{4^{k_1} + 4^{k_2} - 2}{24}\Delta^2
  + \frac{\pi^2}{6\Delta^2}(2 - 4^{-k_1} - 4^{-k_2}).
\end{aligned}\end{equation}
Because $\abs{\Omega_x(\mathbf{r})}, \abs{\Omega_p(\mathbf{s})} < \pi/\Delta$,
every coherent state in $\tau_0$ satisfies
$\abs{\gamma_{\mathbf{r},\mathbf{s}}}^2 < \pi^2/\Delta^2$. For any integer
$K \ge 1$, the Poisson tail bound $e^{-u}\sum_{j=K}^\infty u^j/j! \le u^K/K!$
($u \ge 0$) therefore implies
\begin{equation}\label{eq:2d-qsp-tail}
p_{\mathrm{tail}} \coloneqq \tr[(I_B - \Pi_{K-1})\tau_0]
\le \frac{(\pi^2/\Delta^2)^K}{K!}.
\end{equation}

\textbf{Multi-level polar decoder and single-mode fidelity.} Decoding only
displaced vacuum ($K = 1$) leaves $O(1/\Delta^2)$ excited-Fock error in
$\tau_0$, whereas tracking $K = \floor{\Delta^2/24}$ displaced Fock levels
suppresses both $p_{\mathrm{tail}}$ and the Gram-matrix overlap to
$e^{-\Omega(\Delta^2)}$. For $\Delta \ge 8$, set
$K \coloneqq \floor{\Delta^2/24} \ge 2$ and define
$M: \mathcal{H}_A \otimes \CC^K \to \mathcal{H}_B$ by
$M(\ket{\mu}_X \otimes \ket{r}) \coloneqq e^{i\phi(\mu)} D(\alpha_\mu)\ket{r}_B$
($0 \le r \le K - 1$), with Gram matrix $G^{(K)} \coloneqq M^\dagger M$. From
$D(\alpha) = e^{-\abs{\alpha}^2/2} e^{\alpha a^\dagger} e^{-\alpha^* a}$,
$\bra{r}D(\alpha)\ket{s} = e^{-\abs{\alpha}^2/2}\sum_{j=0}^{\min(r,s)}\frac{\sqrt{r! s!}}{j!(r-j)!(s-j)!}\alpha^{r-j}(-\alpha^*)^{s-j}$.
Using
$\frac{\sqrt{r! s!}}{j!(r-j)!(s-j)!} = \sqrt{\binom{r}{j}\binom{s}{j}}/\sqrt{(r-j)!(s-j)!}$
and $\abs{\alpha}^q/\sqrt{q!} = (2\sqrt{2})^q \sqrt{(\abs{\alpha}^2/8)^q/q!} \le (2\sqrt{2})^q e^{\abs{\alpha}^2/16}$,
Cauchy--Schwarz gives for all $r, s \in \ZZ_{\ge 0}$ and $\alpha \in \CC$,
\begin{equation}\begin{aligned}
\abs{\bra{r}D(\alpha)\ket{s}}
&\le e^{-3\abs{\alpha}^2/8} \sum_{j=0}^{\min(r,s)}
  \sqrt{\binom{r}{j}\binom{s}{j}}(2\sqrt{2})^{r+s-2j} \\
&\le e^{-3\abs{\alpha}^2/8}(1 + 8)^{r/2}(1 + 8)^{s/2}
= 3^{r+s} e^{-3\abs{\alpha}^2/8}.
\end{aligned}\end{equation}
Unitarity of $D(\alpha_\mu)$ gives $G^{(K)}_{(\mu,r),(\mu,s)} = \delta_{r,s}$,
while for $\mu \ne \nu$, $\{\alpha_\mu\}$ lies on a grid of spacing
$\Delta/\sqrt{2}$, so off-diagonal blocks correspond to distinct
$(a, b) \in \ZZ^2 \setminus \{(0, 0)\}$ with
$\abs{G^{(K)}_{(\mu,r),(\nu,s)}} \le 3^{r+s} e^{-3\Delta^2(a^2+b^2)/16}$.
Summing over $0 \le s \le K - 1$ and $(a, b) \ne (0, 0)$ yields the Gershgorin
bound $\norm{G^{(K)} - I_{d_k K}}_{\mathrm{op}} \le \eta_G$, where
\begin{equation}
\eta_G \coloneqq 9^K e^{-3\Delta^2/16} \le e^{-(\frac{3}{16} - \frac{\ln 9}{24})\Delta^2} \le e^{-\Delta^2/11} < 1
\end{equation}
for all $\Delta \ge 8$ (using $4T + 4T^2 \le 5 e^{-3\Delta^2/16}$ for
$T = \sum_{j=1}^\infty e^{-3\Delta^2 j^2/16}$ and $5 \cdot 3^{K-1}(3^K - 1)/2 < 9^K$).
Thus $G^{(K)}$ is invertible, $W \coloneqq M (G^{(K)})^{-1/2}$ is an isometry,
and $\mathcal{D}_K(Y) \coloneqq \tr_{\CC^K}[W^\dagger Y W] + \tr[(I_B - W W^\dagger)Y]\,\omega_k$
is CPTP.

Let $\iota_K: \CC^K \to \mathcal{H}_B$ be the inclusion
$\iota_K \ket{r} \coloneqq \ket{r}_B$ ($\iota_K^\dagger \iota_K = I_K$,
$\iota_K \iota_K^\dagger = \Pi_{K-1}$), and set
$\Gamma \coloneqq d_k^{-1}\sum_\mu (\bra{\mu}_X \otimes I_K) W^\dagger e^{i\phi(\mu)} D(\alpha_\mu): \mathcal{H}_B \to \CC^K$,
which obeys $\norm{\Gamma}_{\mathrm{op}} \le 1$ as an average of contractions.
Retaining only the Kraus operators $D_r \coloneqq (I_A \otimes \bra{r}) W^\dagger$
($0 \le r \le K - 1$) of $\mathcal{D}_K$ and evaluating
\eqref{eq:entanglement-fidelity} on
$\ket{\Omega}_{RA} = d_k^{-1/2}\sum_\mu \ket{\mu}_R \otimes \ket{\mu}_X$ gives
\begin{equation}\begin{aligned}
F_e(\omega_k, \mathcal{D}_K \circ \mathcal{E}^{(k)})
&\ge \sum_{r=0}^{K-1} \bra{\Omega}(I_R \otimes D_r) \\
&\quad \times (\id_R \otimes \mathcal{E}^{(k)})(\Omega)(I_R \otimes D_r^\dagger)\ket{\Omega} \\
&= \sum_{r=0}^{K-1} \bra{r}\Gamma \tau_0 \Gamma^\dagger\ket{r}
= \norm{\Gamma \tau_0^{1/2}}_2^2.
\end{aligned}\end{equation}
Because $e^{i\phi(\mu)} D(\alpha_\mu)\iota_K = M(\ket{\mu}_X \otimes I_K)$ and
$W^\dagger M = (G^{(K)})^{1/2}$, we have
$\Gamma\iota_K - I_K = d_k^{-1}\sum_\mu (\bra{\mu}_X \otimes I_K)((G^{(K)})^{1/2} - I_{d_k K})(\ket{\mu}_X \otimes I_K)$,
so $\norm{\Gamma\iota_K - I_K}_{\mathrm{op}} \le \norm{(G^{(K)})^{1/2} - I_{d_k K}}_{\mathrm{op}} \le \norm{G^{(K)} - I_{d_k K}}_{\mathrm{op}} \le \eta_G$
(using $\abs{\sqrt{\lambda} - 1} \le \abs{\lambda - 1}$ for $\lambda > 0$).
Splitting $\tau_0^{1/2} = \iota_K\iota_K^\dagger \tau_0^{1/2} + (I_B - \Pi_{K-1})\tau_0^{1/2}$
in Hilbert--Schmidt norm with
$\norm{\iota_K^\dagger \tau_0^{1/2}}_2 = \sqrt{\tr[\Pi_{K-1}\tau_0]} = \sqrt{1 - p_{\mathrm{tail}}}$,
$\norm{(I_B - \Pi_{K-1})\tau_0^{1/2}}_2 = \sqrt{p_{\mathrm{tail}}}$, and
$\norm{A B}_2 \le \norm{A}_{\mathrm{op}}\norm{B}_2$ gives
$\norm{\Gamma \tau_0^{1/2}}_2 \ge [(1 - \eta_G)\sqrt{1 - p_{\mathrm{tail}}} - \sqrt{p_{\mathrm{tail}}}]_+$.
Squaring via $([x - y]_+)^2 \ge x^2 - 2 x y$ ($x, y \ge 0$) and
$(1 - \eta_G)^2(1 - p_{\mathrm{tail}}) \ge 1 - 2\eta_G - p_{\mathrm{tail}}$
yields
\begin{equation}
F_e(\omega_k, \mathcal{D}_K \circ \mathcal{E}^{(k)})
\ge 1 - 2\eta_G - p_{\mathrm{tail}} - 2\sqrt{p_{\mathrm{tail}}}.
\end{equation}
For $\Delta^2 \in [64, 72)$ ($K = 2$), monotonicity in $\Delta$ and direct
substitution at $\Delta = 8$ in \eqref{eq:2d-qsp-tail} give
$2\eta_G + p_{\mathrm{tail}} + 2\sqrt{p_{\mathrm{tail}}} < 0.24 < 4 e^{-72/32} \le 4 e^{-\Delta^2/32}$.
For $\Delta^2 \ge 72$ ($K \ge 3$), we have $K = \floor{\Delta^2/24} \ge \Delta^2/32$,
$K! \ge (K/e)^K$, and $e\pi^2/(\Delta^2 K) \le e\pi^2/216 < e^{-2}$, so
$p_{\mathrm{tail}} \le e^{-2K} \le e^{-\Delta^2/16}$ and
$2\eta_G \le 2 e^{-\Delta^2/11} \le e^{-\Delta^2/32}$. Hence
$1 - F_e(\omega_k, \mathcal{D}_K \circ \mathcal{E}^{(k)}) \le 4 e^{-\Delta^2/32}$
for all $\Delta \ge 8$.

\textbf{Multi-mode extension (part~1).} For general $1 \le m \le n$, partition
the $n$ qubits into $r_{\mathrm{hi}} \coloneqq n - m\floor{\ell}$ blocks of size
$k_{\mathrm{hi}} \coloneqq \floor{\ell} + 1$ and
$r_{\mathrm{lo}} \coloneqq m - r_{\mathrm{hi}}$ blocks of size
$k_{\mathrm{lo}} \coloneqq \floor{\ell}$, and run the single-mode circuit
and decoder independently on each mode with
$\Delta = \max(8, \sqrt{32 \ln(4m/\varepsilon)})$. Since $\omega$ factorizes
across the $m$ blocks,
$F_e(\omega, \mathcal{D}_K \circ \mathcal{E}) \ge (1 - 4 e^{-\Delta^2/32})^m \ge (1 - \varepsilon/m)^m \ge 1 - \varepsilon$.
On each block of $k \ge 1$ qubits, $2^{k_1} + 2^{k_2} \le (3/\sqrt{2}) 2^{k/2}$
and $\sqrt{2}\pi/\Delta < \Delta/\sqrt{2}$ (valid for all $\Delta > \sqrt{2\pi}$)
give $b_L^{(k)} < \frac{3}{4}\Delta 2^{k/2}$, while
$4^{k_1} + 4^{k_2} \le \frac{5}{2} 2^k$ and $\pi^2/(3\Delta^2) < \Delta^2/12$
(for $\Delta \ge 8$) give $E_\omega^{(k)} < \frac{5}{48}\Delta^2 2^k$. Writing
$\theta \coloneqq \ell - \floor{\ell} \in [0, 1)$, we have (by $u \le e^{u - 1}$)
$(1 - \theta + \theta\sqrt{2}) 2^{-\theta/2} \le (\sqrt{2} - 1)/\ln\sqrt{2} < 4/3$
and $(1 + \theta) 2^{-\theta} \le 2/(e \ln 2) < 6/5$, so summing over all $m$
modes yields \eqref{eq:2d-qsp-bounds}.

\textbf{Single-mode native inverse decoder (part~2).} For $\mathcal{D}_{\mathrm{inv}}$
at $m = 1$ and arbitrary $\Delta > 0$ (setting $n_1 \coloneqq \floor{n/2}$ and
$n_2 \coloneqq \ceil{n/2}$), no Gram matrix is needed because retaining only the
$\ket{0}_B$ outcome of $\tr_B$ yields the Kraus operator
$D_0 = (I_A \otimes \bra{0}_B) (V^{(n)})^\dagger (\ket{0^n}_Z \otimes I_B) = E_{0^n}^\dagger$,
the exact adjoint of the $\ket{0^n}_Z$-trace Kraus operator
$E_{0^n} = \sum_\mu e^{i\phi(\mu)} D(\alpha_\mu)\ket{\Phi_{0^n}}\bra{\mu}_X$
of $\mathcal{E}^{(n)}$, where
$\ket{\Phi_{0^n}} = C_p(\hat{p}) C_x(\hat{x})\ket{0}_B$,
$C_x(\hat{x}) \coloneqq \prod_{j=1}^{n_1} \cos(\theta_{x,j}\hat{x})$, and
$C_p(\hat{p}) \coloneqq \prod_{j=1}^{n_2} \cos(\theta_{p,j}\hat{p})$.
Evaluating \eqref{eq:entanglement-fidelity} on $\ket{\Omega}_{RA}$ and keeping
only the Kraus operator $D_0 E_{0^n} = E_{0^n}^\dagger E_{0^n}$ gives
$F_e(\omega, \mathcal{D}_{\mathrm{inv}} \circ \mathcal{E}) \ge \abs{\bra{\Omega}(I_R \otimes E_{0^n}^\dagger E_{0^n})\ket{\Omega}}^2 = (d^{-1}\tr[E_{0^n}^\dagger E_{0^n}])^2 = \norm{\Phi_{0^n}}^4$.
Setting $\ket{\psi_x} \coloneqq C_x(\hat{x})\ket{0}_B$ and using
$1 - \prod_j \cos^2(\theta_j u) \le \sum_j \theta_j^2 u^2$ with
$\sum_{j=1}^{k} \theta_j^2 < \pi^2/(3\Delta^2)$ and
$\bra{0}\hat{x}^2\ket{0} = 1/2$ gives
$\norm{\psi_x}^2 \ge 1 - \pi^2/(6\Delta^2)$ and
$\norm{\Phi_{0^n}}^2 \ge \norm{\psi_x}^2 - (\pi^2/(3\Delta^2))\bra{\psi_x}\hat{p}^2\ket{\psi_x}$.
Expanding
$\ket{\psi_x} = 2^{-n_1}\sum_{\mathbf{r} \in \{\pm 1\}^{n_1}} e^{i\Omega_x(\mathbf{r})\hat{x}}\ket{0}_B$
and applying the triangle inequality and Cauchy--Schwarz gives
\begin{equation}\begin{aligned}
\bra{\psi_x}\hat{p}^2\ket{\psi_x}
&\le \frac{1}{2^{n_1}}\sum_{\mathbf{r}} \bra{0}(\hat{p} + \Omega_x(\mathbf{r}))^2\ket{0} \\
&= \frac{1}{2} + \sum_{j=1}^{n_1} \theta_{x,j}^2
\le \frac{1}{2} + \frac{\pi^2}{3\Delta^2}.
\end{aligned}\end{equation}
Substituting these bounds yields
$\norm{\Phi_{0^n}}^2 \ge 1 - \pi^2/(3\Delta^2) - \pi^4/(9\Delta^4)$
and hence \eqref{eq:2d-qsp-inverse-decoder}. At
$\Delta = \pi/\sqrt{\varepsilon} > \pi > \sqrt{2\pi}$, the bracket exceeds
$1 - \frac{4}{9}\varepsilon$, so
$F_e(\omega, \mathcal{D}_{\mathrm{inv}} \circ \mathcal{E}) > 1 - \varepsilon$
with $b_L = b_L^{(n)} < \frac{3\pi}{4}\varepsilon^{-1/2} 2^{n/2} = O(\varepsilon^{-1/2} 2^{n/2})$.
\qedhere
\end{proof}

\subsection{Proofs of the continuous-time drive and squeezing bounds}\label{app:proofs-drives}

\thmDriveSqueezingEnvelope*

\begin{proof}
We bound the linear-drive contribution mode by mode on $\dom(\hat{N}^{1/2})$
for part~(1), then bound the squeezing term directly by Cauchy--Schwarz and
integrate a linear differential inequality for $\sqrt{E(t) + m/2}$ for part~(2).
Write $H_{\mathrm{lin}}(t)$ and $H_{\mathrm{sq}}(t)$ for the linear-drive and
squeezing terms in \eqref{eq:methods-hamiltonian}. Since
$[H_0(t), \hat{N}] = 0$, only $H_{\mathrm{lin}}(t)$ and $H_{\mathrm{sq}}(t)$
contribute to $\dv{E}{t} = i\expval{[H(t), \hat{N}]}$ almost everywhere on
$[0, T]$ as a quadratic form on $\dom(\hat{N}^{1/2})$ (so $E(t) < \infty$
suffices without higher moments). Using $[a_j^\dagger, \hat{N}] = -a_j^\dagger$,
$[F_j(t), a_j^\dagger] = 0$ (as $F_j(t)$ acts only on $A$), and Cauchy--Schwarz
on $\expval{a_j^\dagger F_j(t)} = \tr[(a_j \rho(t)^{1/2})^\dagger(F_j(t)\rho(t)^{1/2})]$
gives
\begin{equation}\begin{aligned}
\abs*{i\expval{[H_{\mathrm{lin}}(t), \hat{N}]}}
&= \abs*{2\sum_{j=1}^m \operatorname{Im}\expval{a_j^\dagger F_j(t)}} \\
&\le 2\sum_{j=1}^m \norm{F_j(t)}_{\mathrm{op}} \sqrt{\expval{\hat{n}_j}} \\
&\le 2\norm{F(t)} \sqrt{E(t)}.
\end{aligned}\end{equation}
When $K(t) = 0$ almost everywhere, $\abs*{\dv{E}{t}} \le 2\norm{F(t)}\sqrt{E(t)}$
almost everywhere. For any $\eta > 0$, $\sqrt{E(t) + \eta}$ is absolutely
continuous on $[0, T]$ with derivative at most $\norm{F(t)}$ almost everywhere.
Integrating over $[0, T]$, using $E(0) \le E_0$, and letting $\eta \to 0^+$
gives $\sqrt{E(T)} \le \sqrt{E_0} + \Lambda(T)$, proving part~(1).

For general $K(t)$, let $\kappa(t) \coloneqq \norm{K(t)}_{\mathrm{op}}$ and let
$\overline{K(t)}$ be its entrywise complex conjugate
($\norm{\overline{K(t)}}_{\mathrm{op}} = \kappa(t)$). Setting
$X_j \coloneqq a_j^\dagger \rho(t)^{1/2}$ and
$Y_j \coloneqq a_j \rho(t)^{1/2}$ ($1 \le j \le m$) gives
$\sum_{j=1}^m \norm{Y_j}_2^2 = E(t)$ and, by $[a_j, a_j^\dagger] = 1$,
$\sum_{j=1}^m \norm{X_j}_2^2 = E(t) + m$. Because
$[a_j^\dagger a_{j'}^\dagger, \hat{N}] = -2 a_j^\dagger a_{j'}^\dagger$, the
quadratic form on $\dom(\hat{N}^{1/2})$ equals
$i\expval{[H_{\mathrm{sq}}(t), \hat{N}]} = 2\operatorname{Re}\sum_{j,j'=1}^m K_{j j'}^*(t)\,\tr(X_j^\dagger Y_{j'})$.
Viewing $\mathbf{X} \coloneqq (X_1, \dots, X_m)$ and
$\mathbf{Y} \coloneqq (Y_1, \dots, Y_m)$ as Hilbert--Schmidt vectors with
inner product
$\langle \mathbf{X}, \mathbf{Y}\rangle \coloneqq \sum_{j=1}^m \tr(X_j^\dagger Y_j)$,
this sum is $\langle \mathbf{X}, \overline{K(t)}\mathbf{Y}\rangle$, so
Cauchy--Schwarz and AM--GM yield
\begin{equation}\begin{aligned}
\abs*{i\expval{[H_{\mathrm{sq}}(t), \hat{N}]}}
&\le 2\kappa(t)\norm{\mathbf{X}}_2 \norm{\mathbf{Y}}_2 \\
&= 2\kappa(t)\sqrt{E(t)(E(t) + m)} \\
&\le 2\kappa(t)\left(E(t) + \frac{m}{2}\right).
\end{aligned}\end{equation}
Combining both bounds gives, almost everywhere on $[0, T]$,
$\dv{E}{t} \le 2\norm{F(t)}\sqrt{E(t) + m/2} + 2\kappa(t)(E(t) + m/2)$. Setting
$y(t) \coloneqq \sqrt{E(t) + m/2}$ (absolutely continuous and bounded below by
$\sqrt{m/2} > 0$) yields $\dv{y}{t} \le \norm{F(t)} + \kappa(t) y(t)$ almost
everywhere on $[0, T]$. Since $\kappa \in L^1([0, T])$, $R(t)$ is absolutely
continuous on $[0, T]$ with $\dv{R}{t} = \kappa(t)$ almost everywhere, so
$e^{-R(t)} y(t)$ is absolutely continuous with derivative at most
$e^{-R(t)}\norm{F(t)}$ almost everywhere. Integrating over $[0, T]$ and using
$E(0) \le E_0$ proves part~(2). \qedhere
\end{proof}

\corDriveTimeSqueezing*

\begin{proof}
At $t = T$ on $\rho \otimes \sigma_{0,B}$, Theorem~\ref{thm:compression-energy}
gives $E(T) = E_\rho \ge B_\rho$. When $K(t) = 0$ and
$\norm{F_j(t)}_{\mathrm{op}} \le g$ almost everywhere, we have
$\norm{F(t)} \le \sqrt{m}\, g$ almost everywhere, hence
$\Lambda(T) \le \sqrt{m}\, g T$, and part~(1) of
Theorem~\ref{thm:drive-squeezing-envelope} proves part~(1). For part~(2), since
$R(t) \ge 0$ and thus $e^{-R(t)} \le 1$ for all $t \in [0, T]$, part~(2) of
Theorem~\ref{thm:drive-squeezing-envelope} and $E_\rho \ge B_\rho$ yield
\eqref{eq:squeeze-tradeoff}. Now take $\rho = \omega$ with $d = 2^n$, fix
$\varepsilon \in (0, 1)$, and set $a \coloneqq 1 - \varepsilon$, so
$B_\omega = B_{n,m}$ by Corollary~\ref{cor:uniform-source-energy} and
\eqref{eq:Bnm-def}. Whenever $1 \le m = o(n / \log n)$ (including fixed $m$),
we have $n/m \ge \log_2(4 e / a)$ and $m \le n$ for all sufficiently large $n$,
so part~(3) of Corollary~\ref{cor:energy-scaling-regimes} gives
$B_{n,m} \ge (a^3/(64 e)) m 2^{n/m}$. If $E_0, \Lambda(T) = \poly(n)$, then
$1/\sqrt{2} \le \sqrt{E_0 + m/2} + \Lambda(T) = \poly(n)$, and taking
logarithms in \eqref{eq:squeeze-tradeoff} gives
\begin{equation}
R(T) \ge \frac{\ln 2}{2} \frac{n}{m} + \frac{1}{2}\ln\left(\frac{a^3 m}{64 e}\right) - O(\log n)
= \Omega(n/m),
\end{equation}
since $m \ge 1$ bounds the second term below by a constant while
$\log n = o(n/m)$. \qedhere
\end{proof}

\propSqueezedLoadingTightness*

\begin{proof}
We flatten every layer of Proposition~\ref{prop:2d-qsp-tightness}'s unitary
$V^{(k)} = U_p U_x$ to constant displacement amplitude by conjugating with
$S(\pm(j - 1)\ln 2)$ and telescoping adjacent squeezers into $\pm\ln 2$ steps.
Under \eqref{eq:methods-hamiltonian} with $H_0(t) \equiv 0$, a real diagonal
pulse $K(t) = \mathrm{diag}(\kappa_1, \dots, \kappa_m)$ ($\abs{\kappa_s} \le \kappa$)
over duration $\tau$ generates $\bigotimes_{s=1}^m S_s(r_s)$, where
$S(r) \coloneqq \exp[\frac{r}{2}((a^\dagger)^2 - a^2)]$ and $r_s = \kappa_s \tau$.
In Proposition~\ref{prop:2d-qsp-tightness}'s quadrature convention,
$S(r)^\dagger a S(r) = a \cosh r + a^\dagger \sinh r$ gives
$S(r)^\dagger \hat{x} S(r) = e^{r}\hat{x}$ and
$S(r)^\dagger \hat{p} S(r) = e^{-r}\hat{p}$, so for all $c, \theta, r \in \RR$
and every single-qubit Pauli $P$,
\begin{equation}\begin{aligned}
e^{i c \hat{p} P} &= S(r)\, e^{i(c e^{-r})\hat{p} P}\, S(-r), \\
e^{i \theta \hat{x} P} &= S(r)\, e^{i(\theta e^{r})\hat{x} P}\, S(-r).
\end{aligned}\end{equation}
On one mode carrying $k = k_1 + k_2 \ge 1$ qubits ($k_1 = \floor{k/2}$,
$k_2 = \ceil{k/2}$), recall from Proposition~\ref{prop:2d-qsp-tightness} that
$V^{(k)} = U_p U_x$ with
$G_{x,j} = e^{-i\theta_{x,j}\hat{x} Y_j} e^{-i c_{x,j}\hat{p} X_j}$
($1 \le j \le k_1$) and
$G_{p,j} = e^{-i\theta_{p,j}\hat{p} Y_j} e^{+i c_{p,j}\hat{x} X_j}$
($1 \le j \le k_2$), where $\abs{c_{x,j}} = \abs{c_{p,j}} = \Delta 2^{j-2}$
and $\theta_{x,j} = \theta_{p,j} = \pi/(2^j \Delta)$. Taking
$r_j \coloneqq (j - 1)\ln 2$ with $r = r_j$ on $G_{x,j}$ and $r = -r_j$ on
$G_{p,j}$ gives $G_{x,j} = S(r_j) \tilde{G}_{x,j} S(-r_j)$ and
$G_{p,j} = S(-r_j) \tilde{G}_{p,j} S(r_j)$, where every rescaled gate has
$j$-independent magnitudes
$\abs{\tilde{c}_{x,j}} = \abs{\tilde{c}_{p,j}} = \Delta/2$ and
$\tilde{\theta}_{x,j} = \tilde{\theta}_{p,j} = \pi/(2\Delta)$.

Using $S(a) S(b) = S(a + b)$ and $r_1 = 0$, adjacent squeezers telescope into
$S(r_{j+1} - r_j) = S(\ln 2)$ inside $U_x$ and
$S(r_j - r_{j+1}) = S(-\ln 2)$ inside $U_p$, yielding the exact operator
identity (for $k \ge 2$, while $V^{(1)} = \tilde{G}_{p,1}$ uses zero squeezing)
\begin{equation}\begin{aligned}
V^{(k)}
&= \tilde{G}_{p,1} S(-\ln 2) \cdots S(-\ln 2) \tilde{G}_{p,k_2}
   S\bigl((k_2 - 1)\ln 2\bigr) \\
&\quad \times \tilde{G}_{x,1} S(\ln 2) \cdots S(\ln 2) \tilde{G}_{x,k_1}
   S\bigl(-(k_1 - 1)\ln 2\bigr).
\end{aligned}\end{equation}
Because this reproduces Proposition~\ref{prop:2d-qsp-tightness}'s $V(\Delta)$
on every mode, $E_\omega < \frac{1}{8} m \Delta^2\, 2^\ell$ and the polar
decoder $\mathcal{D}_K$ ($F_e \ge 1 - \varepsilon$) carry over verbatim. Each
$\tilde{G}_{x,j}$ or $\tilde{G}_{p,j}$ comprises two constant-amplitude
conditional-displacement pulses of amplitudes $\Delta/(2\sqrt{2})$ and
$\pi/(2\sqrt{2}\Delta)$, realized under \eqref{eq:methods-hamiltonian} with
$H_0(t) \equiv 0$ by constant Pauli drives
$F_s \in \{\pm g X_r, \pm i g X_r, \pm g Y_r, \pm i g Y_r\}$
($\norm{F_s}_{\mathrm{op}} = g$) over total duration
$(\Delta + \pi/\Delta)/(2\sqrt{2}\, g)$ (equivalently $\mathrm{CD}(\beta)$
conjugated by single-qubit rotations), giving discrete budget
$b_L = \frac{n}{2\sqrt{2}}(\Delta + \pi/\Delta)$ across all $n$ qubits. The
integrated squeezing on a $k$-qubit block is
$R^{(k)} = 2\max(k_1 - 1, 0)\ln 2 + 2\max(k_2 - 1, 0)\ln 2 = 2\max(k - 2, 0)\ln 2$.

We run the $m$ blocks ($r_{\mathrm{hi}} = n - m\floor{\ell}$ blocks of size
$k_{\mathrm{hi}} = \floor{\ell} + 1$ with
$(k_1^{\mathrm{hi}}, k_2^{\mathrm{hi}}) \coloneqq (\floor{k_{\mathrm{hi}}/2}, \ceil{k_{\mathrm{hi}}/2})$
and $m - r_{\mathrm{hi}}$ blocks of size $k_{\mathrm{lo}} = \floor{\ell}$) in
parallel with synchronized displacement and squeezing slots. When
$r_{\mathrm{hi}} > 0$, raising $k_{\mathrm{lo}}$ by $1$ increments exactly one
of $(\floor{k/2}, \ceil{k/2})$ by $1$ and leaves the other equal: for odd
$k_{\mathrm{lo}}$, $k_2$ matches across all modes while size-$k_{\mathrm{lo}}$
modes idle during $\tilde{G}_{x, k_1^{\mathrm{hi}}}$ and (when
$k_1^{\mathrm{hi}} \ge 2$) the extra $\ln 2/\kappa$ initial and $S(\ln 2)$
slots, whereas for even $k_{\mathrm{lo}}$, $k_1$ matches across all modes while
size-$k_{\mathrm{lo}}$ modes idle during the extra $\ln 2/\kappa$ intermediate
squeezing gate, $\tilde{G}_{p, k_2^{\mathrm{hi}}}$, and $S(-\ln 2)$ slots. In both
cases all $m$ modes complete $U_x$ and their intermediate squeezing gate simultaneously,
giving
$\Lambda(T) = (\sqrt{m}\floor{\ell} + \sqrt{r_{\mathrm{hi}}})\frac{\Delta + \pi/\Delta}{2\sqrt{2}} \le \sqrt{m}\ceil{\ell}\frac{\Delta + \pi/\Delta}{2\sqrt{2}}$,
$R(T) = \max_s R^{(k_s)} = 2\max(\ceil{\ell} - 2, 0)\ln 2$, and runtime
\eqref{eq:squeezed-loading-time}. For $k \ge 2$, the intermediate prefix
$S((k_2 - 1)\ln 2) U_x$ acts on $\omega_k \otimes \ket{0}\bra{0}$ where $U_x$
yields $\expval{\hat{x}^2} = \frac{1}{2} + \frac{\Delta^2}{12}(4^{k_1} - 1)$
and $\expval{\hat{p}^2} = \frac{1}{2} + \frac{\pi^2}{3\Delta^2}(1 - 4^{-k_1})$
while $S((k_2 - 1)\ln 2)$ rescales $\hat{x} \mapsto 2^{k_2 - 1}\hat{x}$ and
$\hat{p} \mapsto 2^{-(k_2 - 1)}\hat{p}$, giving transient energy
$E_{\mathrm{mid}}^{(k)} = \frac{1}{2}[4^{k_2 - 1}(\frac{1}{2} + \frac{\Delta^2}{12}(4^{k_1} - 1)) + 4^{-(k_2 - 1)}(\frac{1}{2} + \frac{\pi^2}{3\Delta^2}(1 - 4^{-k_1})) - 1] = \Theta(\Delta^2 4^k)$
per mode (and $\Theta(m \Delta^2 4^\ell)$ summed across modes when $\ell \ge 2$).

Finally, in each linear-drive slot active modes address disjoint qubits (one
per block), so the Pauli drives commute and each pulse acts as a finite direct
sum over joint Pauli eigenspaces of Weyl displacements or single-mode squeezers,
keeping any input $\rho \otimes \ket{0^m}\bra{0^m}$ inside the finite span of
multimode Gaussian states ($\subset \bigcap_{p \ge 1}\dom(\hat{N}^p)$). Thus
$E(t)$ is continuous and piecewise real-analytic (hence absolutely continuous
on $[0, T]$), and since the generator is time-independent on each open pulse
interval, $\dv{E}{t} = i\expval{[H(t), \hat{N}]}$ holds classically on every
open interval (hence almost everywhere on $[0, T]$), satisfying the hypotheses
of Theorem~\ref{thm:drive-squeezing-envelope}. \qedhere
\end{proof}

\subsubsection{Tightness construction for the squeezing-free linear-drive bound}\label{app:linear-drive-tightness}

We construct an explicit squeezing-free protocol ($K = 0$, $E_0 = 0$,
unconstrained $H_0(t)$) matching both $\Lambda(T) = \Omega(\sqrt{m}\, 2^{\ell/2})$
and $g T = \Omega(2^{\ell/2})$ from Corollaries~\ref{cor:drive-time-squeezing}
and~\ref{cor:energy-scaling-regimes} up to an $\varepsilon$-dependent factor
for all $m \ge 2$ and $\ell \le m - 1$ ($n \le m(m - 1)$). Let $N_0 \ge 1$ be
the smallest integer with $\binom{N_0 + m - 1}{m - 1} \ge 2^n$, so each
$N$-photon subspace ($N \ge N_0$) holds orthonormal states $\ket{\phi_x^N}$
($x \in \{0, 1\}^n$). Because
$\binom{N + m - 1}{m - 1} = \prod_{j=1}^{m-1}(1 + N/j) \ge (1 + N/(m - 1))^{m - 1}$
and $m \ge 2$, taking $N = \ceil{(m - 1)(2^{n/(m - 1)} - 1)}$ yields
$N_0 \le (m - 1) 2^{n/(m - 1)} \le 2(m - 1) 2^\ell < 2 m 2^\ell$ via
$n/(m - 1) = \ell + \ell/(m - 1) \le \ell + 1$. (By contrast, $m = 1$ has
one-dimensional fixed-$N$ subspaces, while for fixed $m \ge 2$ and $\ell \gg m$,
$\binom{N_0 + m - 1}{m - 1} \le (e(N_0 + m - 1)/(m - 1))^{m - 1}$ forces
$N_0 \ge ((m - 1)/e) 2^{m\ell/(m - 1)} - (m - 1) = \Omega(m 2^{m\ell/(m - 1)})$.)

Set $E \coloneqq \max(2 N_0, 8 \ln(1/\varepsilon))$ and
$T_1 \coloneqq \sqrt{E/m}/g$, and apply three piecewise-constant stages on
$[0, T]$ ($T \coloneqq T_1 + \tau_0$, any $\tau_0 > 0$). First ($H_0 = 0$),
drive all $m$ modes in phase with $F_j(t) = i g I_A$ over $[0, T_1]$ (unitary
$U_{\mathrm{drive}}$) to prepare $\bigotimes_{j=1}^m \ket{\sqrt{E/m}}_j$ at
$\Lambda(T_1) = \sqrt{m}\, g T_1 = \sqrt{E}$. Second ($F = 0$), apply a passive
beam splitter $U_{\mathrm{BS}}$ mapping
$m^{-1/2}\sum_{j=1}^m a_j^\dagger \mapsto a_1^\dagger$ to concentrate this
state into $\ket{\sqrt{E}, 0, \dots, 0} = \sum_{N=0}^\infty c_N \ket{N, 0, \dots, 0}$.
Third ($F = 0$), apply the energy-preserving unitary
$U_{\mathrm{enc}} = I_{N < N_0} \oplus \bigoplus_{N \ge N_0} U_N$ mapping
$\ket{x}\ket{N, 0, \dots, 0} \mapsto \ket{0^n}\ket{\phi_x^N}$ for $N \ge N_0$
and acting trivially on $N < N_0$. Writing $U_N = e^{-i H_N}$ with
$\norm{H_N}_{\mathrm{op}} \le \pi$ gives a bounded generator
$H_{\mathrm{enc}} = 0_{N < N_0} \oplus \bigoplus_{N \ge N_0} H_N$ commuting
strongly with $\hat{N}$. Rescaling the unconstrained $H_0(t)$ generators runs
stages two and three in total duration $\tau_0$ at zero additional $\Lambda$,
with $E(t) = m g^2 t^2$ on $[0, T_1]$ and $E(t) \equiv E$ on $[T_1, T]$,
satisfying Theorem~\ref{thm:drive-squeezing-envelope}.

For $U \coloneqq U_{\mathrm{enc}} U_{\mathrm{BS}} U_{\mathrm{drive}}$, let
$L_s \coloneqq (\bra{s}_A \otimes I_B) U (I_A \otimes \ket{0^m}_B)$
($s \in \{0, 1\}^n$) be the Kraus operators of $\mathcal{E}$,
$p \coloneqq \sum_{N \ge N_0} \abs{c_N}^2$, and
$W\ket{x} \coloneqq p^{-1/2}\sum_{N \ge N_0} c_N \ket{\phi_x^N}$ be the
isometry into the $(\ge N_0)$-photon subspace. Then
$L_{0^n}\ket{x} = \sqrt{p}\, W\ket{x} + \delta_{x, 0^n}\sum_{N < N_0} c_N \ket{N, 0, \dots, 0}$
and $L_s\ket{x} = \delta_{x, s}\sum_{N < N_0} c_N \ket{N, 0, \dots, 0}$
($s \ne 0^n$). Since $W^\dagger \ket{N, 0, \dots, 0} = 0$ for all $N < N_0$, we
get $W^\dagger L_{0^n} = \sqrt{p}\, I_A$ and $W^\dagger L_s = 0$ ($s \ne 0^n$),
annihilating any cross-sector coherence on $s = 0^n$. Hence
$W^\dagger \mathcal{E}(X) W = p X$, so the CPTP decoder
$\mathcal{D}(Y) \coloneqq W^\dagger Y W + \tr[(I_B - W W^\dagger) Y]\tau_A$
realizes $(\mathcal{D} \circ \mathcal{E})(X) = p X + (1 - p)\tr[X]\tau_A$ for
all $X \in \mathcal{T}(A)$ and achieves $F_e(\rho, \mathcal{D} \circ \mathcal{E}) \ge p$
for every source $\rho$. Since $\abs{c_N}^2 = e^{-E} E^N / N!$ and
$N_0 \le E/2$, taking $t = \ln 2$ gives
$1 - p = \sum_{N < N_0} \abs{c_N}^2 \le \sum_{N=0}^\infty e^{t(E/2 - N)} e^{-E} E^N / N! = e^{E(e^{-t} - 1 + t/2)} = e^{-(1 - \ln 2)E/2} \le e^{-E/8} \le \varepsilon$,
so $F_e(\omega, \mathcal{D} \circ \mathcal{E}) \ge 1 - \varepsilon$. With
$N_0 < 2 m 2^\ell$, choosing $\tau_0 \le T_1$ yields
$\Lambda(T) = \sqrt{E} = O(\sqrt{m}\, 2^{\ell/2})$ and
$g T \le 2\sqrt{E/m} = O(2^{\ell/2})$ at fixed $\varepsilon$.

\section{Numerical benchmarks in Hybridlane}\label{sec:benchmarks}
\begin{table*}[t]
\centering
\caption{Single-mode ($m = 1$) Hybridlane~\cite{furches2026hybridlane}
benchmark metrics on $\omega = I_A / 2^n$ from vacuum ($E_0 = 0$) at target
entanglement fidelity $F_e \ge 0.95$ ($\varepsilon = 0.05$). Columns report
Proposition~\ref{prop:sharp-uniform-energy}'s lower bound
$\sqrt{B_{n,1}^{\mathrm{sharp}}}$, lossless Fock block energy
$E_{\mathrm{block}} = (2^n - 1)/2$, and the displacement budget $b_L$ and
encoded photon number $E_\omega$ for 1D non-abelian QSP~\cite{liu2025toward},
optimized phase-space ($\mathrm{CD} + \mathrm{Rot}$), explicit $2n$-$\mathrm{CD}$
2D QSP (Proposition~\ref{prop:2d-qsp-tightness}) under $\mathcal{D}_2$ and
$\mathcal{D}_{\mathrm{pol}}$, and optimized Fock-space ($D + \mathrm{SQR}$)
circuits. For $n = 1$, 2D QSP coincides with 1D QSP.}
\label{tab:benchmark-summary}
\footnotesize
\setlength{\tabcolsep}{4.5pt}
\begin{tabular}{@{}rrrrrrrrrrrrr@{}}
\toprule
& & & \multicolumn{2}{c}{1D QSP} & \multicolumn{2}{c}{Opt.\ Phase-space} & \multicolumn{2}{c}{2D QSP ($\mathcal{D}_2$)} & \multicolumn{2}{c}{2D QSP ($\mathcal{D}_{\mathrm{pol}}$)} & \multicolumn{2}{c}{Opt.\ Fock-space} \\
\cmidrule(lr){4-5}\cmidrule(lr){6-7}\cmidrule(lr){8-9}\cmidrule(lr){10-11}\cmidrule(lr){12-13}
$n$ & $\sqrt{B_{n,1}^{\mathrm{sharp}}}$ & $E_{\mathrm{block}}$ & $b_L$ & $E_\omega$ & $b_L$ & $E_\omega$ & $b_L$ & $E_\omega$ & $b_L$ & $E_\omega$ & $b_L$ & $E_\omega$ \\
\midrule
1 & 0.47 & 0.5  & 1.74  & 2.23    & 1.30  & 0.62  & $-$   & $-$   & $-$   & $-$    & 1.37 & 1.06 \\
2 & 0.89 & 1.5  & 5.82  & 16.85   & 3.71  & 3.76  & 2.99  & 2.89  & 5.08  & 11.31  & 2.44 & 1.80 \\
3 & 1.42 & 3.5  & 13.83 & 77.86   & 5.99  & 7.73  & 5.63  & 8.94  & 10.67 & 39.77  & 3.22 & 3.46 \\
4 & 2.12 & 7.5  & 29.60 & 322.58  & 9.48  & 15.09 & 8.45  & 15.90 & 16.78 & 74.29  & 5.27 & 8.37 \\
5 & 3.07 & 15.5 & 60.95 & 1301.62 & 14.68 & 36.25 & 13.65 & 41.78 & 28.08 & 198.34 & 7.87 & 20.30 \\
\bottomrule
\end{tabular}
\end{table*}

All circuits supporting Section~\ref{sec:hybridlane-benchmarks} are
constructed and simulated with the Hybridlane software
development kit (version 0.8.0)~\cite{furches2026hybridlane} on the
analytic \texttt{default.hybrid} statevector backend in double precision
(\texttt{complex128}), using Hybridlane's static wire-type checker to verify
qubit and qumode wire assignments on every circuit. Gate parameterizations
match Section~\ref{sec:methods} directly. Unconditional and conditional
displacements produce mean photon number $\abs{\alpha}^2$ and $\abs{\beta}^2$
on vacuum. Single-mode squeezing
$S_{\mathrm{HL}}(r, \varphi) \coloneqq \exp[\frac{r}{2}(e^{-i\varphi} a^2 - e^{i\varphi}(a^\dagger)^2)]$
(equal to $S(-r)$ in Proposition~\ref{prop:squeezed-loading-tightness} at
$\varphi = 0$) produces mean photon number $\sinh^2 r$ with integrated
squeezing $R = \abs{r}$, and red-sideband gates $\mathrm{JC}(\theta, \varphi)$
conserve $\hat{N} + Q$, where $Q \coloneqq \ket{e}\bra{e}_r$ is the addressed
qubit's excited-state projector.

For an $n$-qubit unitary encoder $V$ acting on computational basis states
$\ket{x}_A \otimes \ket{0^m}_B$ ($d = 2^n$), we collect the full output
amplitudes $\ket{\Psi_x}_{AB} = \sum_{y=0}^{d-1} \ket{y}_A \otimes \ket{\psi_{y,x}}_B$
via batched evaluation over all $d$ inputs and evaluate the exact encoded
mean photon number $E_\omega = \tr[\hat{N}\mathcal{E}(\omega)]$. To certify
the $(1 - \varepsilon)$-faithful recovery condition \eqref{eq:source-recovery}
under an explicit CPTP decoder, we take a thin singular-value decomposition
$A_0 = U_B S_0 V_A^\dagger$ of the fiducial-branch operator
$A_0 = \sum_x \ket{\psi_{0,x}}_B\bra{x}_A$ retaining all $d$ singular
triplets (including any zero singular values, with $N_{\max}^m \ge d$, so
$U_B$ has $d$ orthonormal columns and $V_A \in U(d)$ is unitary). We then
form the polar isometry $W = U_B V_A^\dagger: \CC^d \to \mathcal{H}_B$
(satisfying $W^\dagger W = V_A V_A^\dagger = I_A$ even if $A_0$ is
rank-deficient) and evaluate the exact entanglement fidelity
$F_e(\omega, \mathcal{D}_{\mathrm{pol}} \circ \mathcal{E})$ of the quantum
channel
$\mathcal{D}_{\mathrm{pol}}(Y) = W^\dagger Y W + \tr[(I_B - W W^\dagger) Y]\, \omega$.

For the explicit two-quadrature non-abelian QSP circuit of
Proposition~\ref{prop:2d-qsp-tightness}, we simulate and wire-type-check the
$2n$-$\mathrm{CD}$-gate circuit directly on \texttt{default.hybrid} for
$n = 2, \dots, 5$. We evaluate both the two-level polar decoder
$\mathcal{D}_2$ (the $K = 2$ specialization of the multi-level decoder
$\mathcal{D}_K$ in Appendix~\ref{app:proofs-isa}) and the single-branch polar
decoder $\mathcal{D}_{\mathrm{pol}}$, determining the minimum grid spacing
$\Delta$ achieving $F_e = 0.95000$ by bisection (the same bisection yields
$\Delta$ for one-dimensional non-abelian QSP~\cite{liu2025toward}). To locate
concrete small-$n$ circuits in Figure~\ref{fig:hybridlane-benchmarks},
we parameterize fixed-depth single-mode ans\"atze across the three ISAs.
Phase-space circuits ($\mathrm{CD}$ and single-qubit $\mathrm{Rot}$) use
$n_{\mathrm{CD}} = 4, 8, 18, 28, 36$ across $n = 1, \dots, 5$. Fock-space
circuits ($D$ and $\mathrm{SQR}$) use $n_D = 2, 3, 5, 5, 8$ displacements with
$4, 6, 16, 24, 48$ Fock-selective rotation levels (two $\mathrm{SQR}$ passes
per qubit for $n \ge 3$), and sideband circuits ($\mathrm{JC}$ and
single-qubit $\mathrm{Rot}$ without two-qubit gates) use $J_L = 1, 7, 18$ for
$n = 1, 2, 3$. The inline-squeezed $n = 3$ sweep of
Figure~\ref{fig:hybridlane-benchmarks}b uses 18 $\mathrm{CD}$ gates
interleaved with single-mode squeezers $S_{\mathrm{HL}}(r_j, \varphi_j)$
constrained to $r_j \ge 0$ and $\sum_j r_j \le R$, anchored at $R = 0$ by the
18-$\mathrm{CD}$ witness of Figure~\ref{fig:hybridlane-benchmarks}a. We
optimize this sweep across $R \in \{0.3, \dots, 2.1\}$ with 19 squeezing
slots via forward-and-backward continuation from pre-squeezed initializations
and neighboring-$R$ seeds, using optimization cutoffs $N_{\mathrm{opt}} = 224$ to
$256$ at $R \ge 1.5$ to suppress truncation bias during search before
re-evaluation at higher cutoffs. Parameters are optimized via JAX
reverse-mode differentiation using multi-start Adam warm-starts followed by
multi-stage L-BFGS-B, with a squared hinge penalty enforcing $F_e \ge 0.95$
alongside norm-defect and top-Fock tail penalties preventing boundary
artifacts during search. Every reported circuit is instantiated,
wire-type-checked, and re-evaluated directly on Hybridlane's
\texttt{default.hybrid} backend across increasing Fock cutoffs $N_{\max}$ and
verified to satisfy all proved bounds in Section~\ref{sec:results}. Complete
single-mode benchmark metrics for Figure~\ref{fig:hybridlane-benchmarks}a and
the explicit two-quadrature QSP circuits are collected in
Table~\ref{tab:benchmark-summary}.

A practical lesson for continuous-variable circuit simulation emerges from
the cutoff sweeps in Table~\ref{tab:fock-convergence}. Because
\texttt{default.hybrid} exponentiates truncated anti-Hermitian generators,
truncated gates remain strictly unitary even when a displaced or antisqueezed
wavepacket hits the cutoff ceiling $N_{\max}$, keeping state-norm defects
below $4 \times 10^{-14}$ despite severe boundary-reflection error. At $n = 5$,
for instance, one-dimensional non-abelian QSP maintains unit norm at
$N_{\max} = 2048$ yet collapses to $F_e = 0.296$ (stabilizing only above
$N_{\max} = 4096$), and the inline-squeezed $n = 3, R = 2.1$ circuit likewise
preserves unit norm at $N_{\max} = 128$ while drifting to $F_e = 0.943$
(stabilizing above $N_{\max} = 512$). Norm conservation alone therefore cannot
certify Fock-space convergence, and explicit cutoff sweeps are required. Across
every benchmark reported in Section~\ref{sec:hybridlane-benchmarks},
Figure~\ref{fig:hybridlane-benchmarks}, and Table~\ref{tab:benchmark-summary},
the upper two cutoffs agree to better than $10^{-6}$ in $F_e$ and $10^{-5}$ in
$E_\omega$.

\newpage

\begin{table}[t]
\centering
\caption{Fock-cutoff convergence sweeps in Hybridlane~\cite{furches2026hybridlane}
across representative single-mode ($m = 1$) circuits from
Section~\ref{sec:hybridlane-benchmarks}. State-norm defects
$\abs{1 - \min_x \norm{\Psi_x}^2}$ remain below $4 \times 10^{-14}$ across
all entries, showing that norm conservation alone does not detect truncation
bias when a wavepacket hits the Fock boundary.}
\label{tab:fock-convergence}
\footnotesize
\setlength{\tabcolsep}{4pt}
\begin{tabular}{@{}lrrr@{}}
\toprule
Circuit family ($m = 1$) & $N_{\max}$ & $F_e$ & $E_\omega$ \\
\midrule
Non-abelian QSP & 512 & 0.379633 & 218.201802 \\
($n = 4, r = 0$) & 1024 & 0.950000 & 322.577057 \\
 & 1152 & 0.950000 & 322.577057 \\
\addlinespace[3pt]
Non-abelian QSP & 2048 & 0.296454 & 873.238537 \\
($n = 5, r = 0$) & 3072 & 0.888296 & 1213.735832 \\
 & 4096 & 0.950000 & 1301.619756 \\
 & 4608 & 0.950000 & 1301.619756 \\
\addlinespace[3pt]
Optimized phase-space & 192 & 0.951626 & 36.248065 \\
($n = 5, R = 0$) & 384 & 0.951626 & 36.248065 \\
 & 512 & 0.951626 & 36.248065 \\
\addlinespace[3pt]
Optimized Fock-space & 112 & 0.950114 & 20.298772 \\
($n = 5, R = 0$) & 256 & 0.950114 & 20.298772 \\
 & 384 & 0.950114 & 20.298772 \\
\addlinespace[3pt]
Inline-squeezed phase-space & 128 & 0.943124 & 19.619535 \\
($n = 3, R = 2.1$) & 256 & 0.951401 & 20.120695 \\
 & 512 & 0.951660 & 20.133114 \\
 & 768 & 0.951660 & 20.133121 \\
 & 1024 & 0.951660 & 20.133122 \\
\bottomrule
\end{tabular}
\end{table}

Numerical simulation, analysis, and figure-generation code supporting
Section~\ref{sec:hybridlane-benchmarks}, Figure~\ref{fig:pipeline}, and
Figure~\ref{fig:hybridlane-benchmarks} was developed with assistance from
Anthropic's Claude Opus 5 and Google's Gemini 4 family. All AI-assisted code
was reviewed, tested, and verified by the authors, who confirmed the
accuracy and reproducibility of all numerical results and figures.

\end{document}